\pdfoutput=1
\documentclass[10pt,letterpaper]{article}

\usepackage[T1]{fontenc}
\usepackage[utf8]{inputenc}
\usepackage{lmodern}
\usepackage{textcomp}
\usepackage{upquote}
\usepackage[margin=0.82in]{geometry}
\usepackage{microtype}
\usepackage{amsmath,amssymb}
\usepackage{graphicx}
\usepackage[table]{xcolor}
\usepackage{booktabs}
\usepackage{multirow}
\usepackage{array}
\usepackage{tabularx}
\usepackage{enumitem}
\usepackage{caption}
\usepackage{listings}
\usepackage[hyphens]{url}
\usepackage{cite}
\usepackage{fancyhdr}
\definecolor{linkblue}{HTML}{0F766E}
\usepackage[colorlinks=true,linkcolor=linkblue,citecolor=linkblue,urlcolor=linkblue,breaklinks=true]{hyperref}

\definecolor{codebg}{HTML}{F8FAFC}
\definecolor{codeframe}{HTML}{CBD5E1}
\definecolor{codecomment}{HTML}{475569}
\definecolor{mutedtxt}{HTML}{475569}
\definecolor{zerotxt}{HTML}{64748B}
\definecolor{sumrow}{HTML}{F1F5F9}
\definecolor{hairline}{HTML}{E2E8F0}
\definecolor{c1low}{HTML}{F0F9F8}
\definecolor{c1mid}{HTML}{D5ECE9}
\definecolor{c1high}{HTML}{B2DFDB}
\definecolor{t1low}{HTML}{FFFBEB}
\definecolor{t1mid}{HTML}{FEF3C7}
\definecolor{t1high}{HTML}{FDE2B8}
\definecolor{t1abort}{HTML}{FEE2E2}
\definecolor{aborttxt}{HTML}{991B1B}
\definecolor{okbg}{HTML}{ECFDF5}
\definecolor{okfg}{HTML}{065F46}
\definecolor{stmergedbg}{HTML}{DCFCE7}
\definecolor{stmergedfg}{HTML}{166534}
\definecolor{streviewbg}{HTML}{FEF3C7}
\definecolor{streviewfg}{HTML}{92400E}
\definecolor{stdeferbg}{HTML}{E2E8F0}
\definecolor{stdeferfg}{HTML}{334155}

\newcommand{\swatch}[1]{\raisebox{-0.4pt}{{\setlength{\fboxsep}{0pt}\setlength{\fboxrule}{0.35pt}\fcolorbox{codeframe}{#1}{\rule{0pt}{5.5pt}\rule{5.5pt}{0pt}}}}}
\newcommand{\badge}[3]{{\setlength{\fboxsep}{1.8pt}\colorbox{#1}{\fontsize{6.6}{7.4}\selectfont\sffamily\bfseries\color{#2}#3}}}
\newcommand{\rqanswer}[2]{%
  \par\vspace{3pt}\noindent
  \begingroup\setlength{\fboxsep}{0pt}%
  \colorbox{codebg}{%
    {\color{linkblue}\vrule width 2.2pt}%
    \hspace{7pt}%
    \begin{minipage}{\dimexpr\textwidth-16.2pt\relax}
      \vspace{4.5pt}\small\textbf{#1 answer:} #2\vspace{4.5pt}
    \end{minipage}%
    \hspace{7pt}%
  }%
  \endgroup\par\vspace{2pt}%
}

\lstdefinestyle{codeblock}{
  basicstyle=\ttfamily\footnotesize,
  backgroundcolor=\color{codebg},
  frame=single,
  rulecolor=\color{codeframe},
  framesep=6pt,
  xleftmargin=6pt,
  xrightmargin=6pt,
  aboveskip=6pt,
  belowskip=6pt,
  breaklines=true,
  breakatwhitespace=false,
  columns=fullflexible,
  keepspaces=true,
  showstringspaces=false,
  upquote=true,
  morestring=[b]',
  morestring=[b]",
  stringstyle=\color{black},
  commentstyle=\color{codecomment}\itshape,
  morecomment=[l]{\#}
}

\hypersetup{
  pdftitle={Behavioral Differential Conformance of OpenAPI 3.0 and 3.1 Tools Across 4,211 Public API Descriptions},
  pdfauthor={Joseph Axisa},
  pdfkeywords={OpenAPI, JSON Schema, differential testing, conformance, API evolution, breaking changes, code generation, empirical software engineering}
}

\title{\Large\bfseries Behavioral Differential Conformance of OpenAPI 3.0 and 3.1 Tools\\Across 4,211 Public API Descriptions}
\author{%
  \textbf{Joseph Axisa}\\[2pt]
  \small Independent Researcher \quad $\cdot$ \quad \href{mailto:josephaxisa@gmail.com}{\texttt{josephaxisa@gmail.com}}\\
  \small ORCID: \href{https://orcid.org/0009-0005-4378-0689}{0009-0005-4378-0689}
}
\date{\small December 2026}

\begin{document}
\maketitle
\thispagestyle{plain}

\begin{abstract}
\noindent
OpenAPI tools usually parse a file into the same syntax tree and still disagree about what the description means. That disagreement is silent, because a tool that alters what a schema accepts still exits cleanly. I measured this across 4,211 public OpenAPI 3.0 and 3.1 descriptions, combining 1,953 from APIs.guru with 2,258 active GitHub descriptions covering OpenAPI 3.1 and multi-file layouts. Rather than diffing outputs as text, I validated each description's own examples at the same JSON Pointer in every tool's resolved output against a reference validator. While four dedicated resolvers produced no verdict disagreements on the descriptions they managed to load (failing on up to 35 of 90 GitHub descriptions), the fifth tool, \texttt{openapi-\allowbreak{}generator 7.26.0}, silently disagreed on 133 examples across 17 of 89 resolved GitHub descriptions. Undoing one output rewrite at a time traced 131 of those disagreements to five rewrites, led by dropping object type declarations (79) and converting 3.1 nullability to the removed 3.0 \texttt{nullable} flag (36) under an OpenAPI 3.1.0 header. That leftover \texttt{nullable} flag is also common in practice, appearing in 384 of 1,855 active GitHub 3.1 descriptions (20.7\%), where 3.1 validators ignore it and the official 3.1 schema raises no error. On 92 readable pairs from 123 consecutive API versions, two breaking-change detectors disagreed on 31 (33.7\%) strictly over policy such as server URLs, while a Go YAML scanner bug blocked 28 other pairs in both tools. Alongside a public 40-case conformance suite (\texttt{oas-\allowbreak{}bench}, Apache-2.0), the study led to nine upstream pull requests across six repositories, six merged or integrated, including a cycle fix that raised Stripe's reported breaking changes from 87 to 407. These were ordinary bugs, not exotic edge cases. They stayed hidden because nothing in the ecosystem tested meaning.

\medskip
\noindent\textbf{Keywords:} OpenAPI; JSON Schema; differential testing; conformance; API evolution; breaking changes; code generation; empirical software engineering
\end{abstract}

\vspace{2pt}
\section{Introduction}\label{sec:1}

An OpenAPI description is read by many programs that never talk to each other. A linter checks it, a bundler flattens its \texttt{\$ref} graph, a code generator turns its schemas into client classes, a gateway validates requests against it, and a diff tool decides whether the next release will break clients. Those programs mostly parse YAML and JSON consistently, but they part ways on what happens next. They each decide, independently, how a relative \texttt{\$ref} resolves across files, what a \texttt{\$ref} with sibling keywords means in OpenAPI 3.0 versus 3.1, whether \texttt{nullable: true} still means anything under \texttt{openapi: 3.1.0}, and which edits to a schema count as breaking.

I call the first part Stage 1 (turn one file into a tree) and the second part Stage 2 (interpret the whole description). Even Stage 1 is not uniformly safe across parser lineages (Section~\ref{sec:6.2}), yet the dominant divergence occurs in Stage 2, echoing earlier findings in metadata catalogs~\cite{ref1} in an ecosystem with a larger tool population and a more formal specification.

The practical problem is that Stage 2 disagreements are silent. A validator that applies \texttt{\$ref} siblings where the specification says to ignore them still exits 0. A generator that drops \texttt{type: object} still produces a package that installs. A diff tool that cannot see past a circular reference reports ``no breaking changes'' with a green check mark. The downstream client accepts payloads it should reject, or a release ships with a change the gate was supposed to catch.

There is no official oracle to settle these questions. The OpenAPI Initiative's conformance project, \texttt{oascomply}~\cite{ref2}, is on hold, and no official conformance suite covers OpenAPI 3.1. The specification itself does not define a breaking change at all. So the only way to find out what tools actually do is to run them, on real descriptions, and compare.

This paper compares meaning rather than text. Two resolvers can legitimately emit different trees for the same description (for example, inlining schemas versus keeping a component table), so textual diffs cannot separate harmless re-serialization from a change in meaning. A description's own embedded examples can. Validating every example against the schema at the same JSON Pointer in each tool's resolved output turns semantic drift into a measurable disagreement against a reference validator, and undoing one rewrite class at a time isolates the responsible code path (Sections~\ref{sec:4.4} and~\ref{sec:4.5}). Alongside those corpus sweeps, a 40-case minimal conformance suite (\texttt{oas-\allowbreak{}bench}~\cite{ref3}) probes individual specification rules that embedded examples rarely trigger. Measured this way, four of five resolvers never disagreed on any description they could resolve, while \texttt{openapi-\allowbreak{}generator} silently disagreed on 24 sampled descriptions mainly by recasting 3.1 schemas in 3.0 vocabulary under a 3.1 header. Two breaking-change detectors disagreed on a third of readable version pairs strictly over policy, and one in five active GitHub 3.1 descriptions still carries \texttt{nullable: true} with no warning from official validation.

This paper makes five contributions:

\begin{enumerate}[leftmargin=1.8em,itemsep=2.5pt,topsep=3pt]

  \item \textbf{A two-corpus prevalence study} (Section~\ref{sec:5.1}) of the constructs that stress Stage 2 across 1,953 APIs.guru descriptions and 2,258 active GitHub descriptions built to cover OpenAPI 3.1 and multi-file layouts, including a six-way source breakdown of the 384 active 3.1 descriptions (20.7\%) that still carry \texttt{nullable: true}.

  \item \textbf{A behavioral differential and counterfactual attribution method} (Sections~\ref{sec:4.4}, \ref{sec:4.5}, \ref{sec:5.3}, and~\ref{sec:5.4}) that evaluates five resolvers by instance verdicts rather than textual diffs and pins 131 of 133 GitHub disagreements in \texttt{openapi-\allowbreak{}generator} on five specific output rewrites.

  \item \textbf{A breaking-change agreement study} (Section~\ref{sec:5.6}) across 123 consecutive version pairs from 56 real APIs, showing that on the 92 pairs both detectors can read, they disagree on a third strictly over policy rather than defect, while a shared Go YAML scanner defect hides 28 further pairs from comparison.

  \item \textbf{Nine upstream pull requests across six repositories} (Section~\ref{sec:6}), six merged or integrated as of 21 December 2026 and eight carrying regression tests derived from the study, with measured before-and-after effects on public descriptions such as Stripe's and DocuSign's (several defects reported against pinned 11 October 2026 releases have since been fixed upstream).

  \item \textbf{\texttt{oas-\allowbreak{}bench}}, a 40-case specification-grounded conformance suite released alongside the corpus scripts and pinned manifests under the Apache License 2.0~\cite{ref3}.

\end{enumerate}

\section{Background}\label{sec:2}

\subsection{Stage 1 and Stage 2 for OpenAPI}\label{sec:2.1}

\begin{figure}[tbp]
\centering
\includegraphics[width=0.88\textwidth]{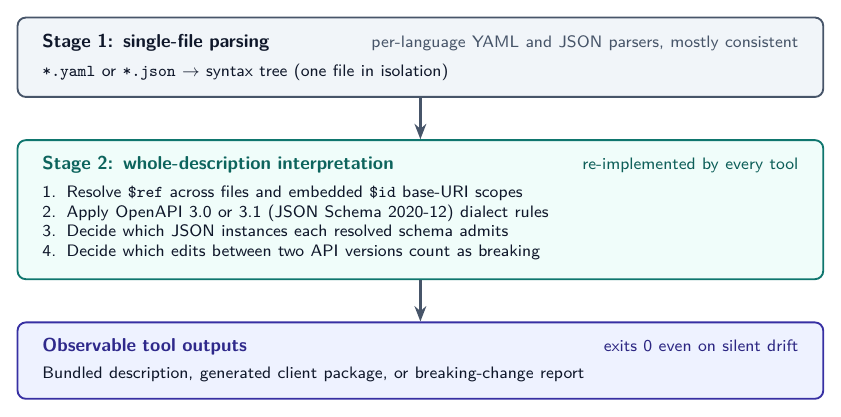}
\caption{Every OpenAPI tool relies on a Stage 1 parser and re-implements Stage 2. The study measures Stage 2 by its observable outputs.}
\label{fig:1}
\end{figure}

An OpenAPI document is a YAML or JSON tree whose Schema Objects follow a JSON Schema dialect. Reading it correctly means more than parsing (Figure~\ref{fig:1}). The reader must:

\begin{enumerate}[leftmargin=1.8em,itemsep=2.5pt,topsep=3pt]

  \item \textbf{Resolve references.} \texttt{\$ref} values are URI references~\cite{ref4} with JSON Pointer fragments~\cite{ref5}. A relative \texttt{\$ref} resolves against the base URI of the document that contains it, which for a multi-file description changes at each file boundary (\texttt{openapi.yaml} to \texttt{schemas/\allowbreak{}orders/\allowbreak{}order.yaml} to \texttt{../\allowbreak{}common/\allowbreak{}money.yaml\#/\allowbreak{}Money}). In OpenAPI 3.1, a Schema Object that declares \texttt{\$id} changes the base URI again for everything inside it~\cite{ref6}.

  \item \textbf{Apply the right schema dialect.} OpenAPI 3.0 Schema Objects are an extended subset of JSON Schema (the 2016 Wright Draft 00) with OpenAPI-specific keywords (\texttt{nullable}, \texttt{discriminator}) and that draft's boolean form of \texttt{exclusiveMinimum}. OpenAPI 3.1 Schema Objects default to full JSON Schema 2020-12 (plus the OpenAPI 3.1 vocabulary; overridable via \texttt{jsonSchemaDialect})~\cite{ref6,ref7}. The two dialects disagree on several keywords, and a document's \texttt{openapi} field decides which rules apply.

  \item \textbf{Decide what instances a schema admits.} For validation purposes, a resolver that rewrites a schema while bundling alters its meaning whenever an instance is accepted or rejected differently than before. (This validation-set view sets aside standalone JSON Schema 2020-12 annotation outputs and \texttt{readOnly}/\texttt{writeOnly} directionality; annotation-dependent keywords such as \texttt{unevaluatedProperties} still affect admitted instances when evaluated by the 2020-12 validator.)

  \item \textbf{Compare two versions.} A diff tool must decide which of the thousands of textual changes between two releases alter the set of admitted requests or responses in a way clients will notice.

\end{enumerate}

\subsection{What changed between 3.0 and 3.1}\label{sec:2.2}

Four changes matter for this study~\cite{ref8,ref9,ref10}.

\textbf{\texttt{\$ref} siblings.} In OpenAPI 3.0 a Reference Object is \texttt{\{"\$ref": "..."\}} and nothing else, and the specification states that any properties added to it SHALL be ignored. In OpenAPI 3.1 Schema Objects, \texttt{\$ref} is an ordinary JSON Schema 2020-12 applicator and sibling keywords apply alongside the referenced schema (non-schema Reference Objects such as Parameters and Responses still permit only \texttt{summary} and \texttt{description}). The same schema bytes therefore mean different things under \texttt{openapi: 3.0.3} and \texttt{openapi: 3.1.0} (Listing~\ref{lst:1}).

\begin{lstlisting}[style=codeblock,caption={The same schema bytes under two dialects (\texttt{Base} requires \texttt{[id]}).},label={lst:1}]
Item:
  $ref: '#/components/schemas/Base'
  required: [name]
# 3.0: siblings are ignored; {"id": 1} is valid
# 3.1: siblings apply;      {"id": 1} is invalid (name missing)

Note:
  type: string
  nullable: true
# 3.0: null is valid
# 3.1: nullable is an unknown keyword; null is invalid
\end{lstlisting}

\textbf{Nullability.} OpenAPI 3.0 expresses a nullable string as \texttt{type: string, nullable: true}. OpenAPI 3.1 removes \texttt{nullable} and uses \texttt{type: [string, "null"]} or a \texttt{oneOf}/\texttt{anyOf} branch with \texttt{type: "null"}. A 3.1 validator treats \texttt{nullable} as an unknown keyword, which JSON Schema 2020-12 says to treat as an annotation with no effect on validation. So a 3.1 document that still says \texttt{nullable: true} has silently become non-nullable.

\textbf{Exclusive bounds.} OpenAPI 3.0 uses \texttt{minimum: 0, exclusiveMinimum: true}. OpenAPI 3.1 uses numeric \texttt{exclusiveMinimum: 0}. A 3.1 schema with a boolean \texttt{exclusiveMinimum} is invalid.

\textbf{\texttt{\$id} and base URIs.} OpenAPI 3.1 Schema Objects may declare \texttt{\$id}, which establishes a new base URI for the schema resource. A relative \texttt{\$ref: tag} inside \texttt{\$id: https://\allowbreak{}example.com/\allowbreak{}schemas/\allowbreak{}pet} resolves to \texttt{https://\allowbreak{}example.com/\allowbreak{}schemas/\allowbreak{}tag}, and if another schema in the document declares that \texttt{\$id}, the reference resolves there without any file or network access.

\subsection{Breaking changes and schema containment}\label{sec:2.3}

The OpenAPI Specification does not define a breaking change. Each diff tool ships its own rule set and its own defaults. To have a tool-independent reference, this study uses schema containment, the operational form of behavioral subtyping~\cite{ref11} and the relation that underlies JSON subschema checking~\cite{ref12}. Let $L(S)$ denote the set of instances a schema $S$ admits. A change to a request schema is compatible only if $L(S_{\mathrm{old}}) \subseteq L(S_{\mathrm{new}})$, so every payload an existing client may send stays valid. A change to a response schema is compatible only if $L(S_{\mathrm{new}}) \subseteq L(S_{\mathrm{old}})$, so every payload the upgraded server may return was already permitted.

Concrete edits follow directly from containment. Under closed objects (\texttt{additionalProperties: false}) or an unconstrained property schema, adding an optional request property is not breaking. Under JSON Schema's open-world default (\texttt{additionalProperties} omitted), adding a typed optional property can newly reject existing payloads that already send that key with another type. Making a request property required is breaking, and adding a value to a response enum is breaking under containment because an existing client may not handle it.

Containment does not settle operational policy. Removing a \texttt{servers} URL changes no schema's instance set, yet may break a generated client that reads endpoint URLs. Removing a component schema that no operation references changes no operation's instance set either, yet a tool may treat any removal as breaking. Both policies turn up in Section~\ref{sec:5.6}. Where a tool's policy differs from containment, I report the divergence as a policy difference rather than a defect.

\section{Corpora}\label{sec:3}

Two corpora were used (Table~\ref{tab:1}). The first is the standard one. The second exists because the first does not cover what matters most for Stage 2.

\subsection{APIs.guru}\label{sec:3.1}

The APIs.guru \texttt{openapi-\allowbreak{}directory}~\cite{ref13} is a long-running public collection of production API descriptions. At commit \texttt{f04b8d0} it held 1,970 \texttt{openapi.yaml} files. I excluded 17 (0.9\%), consisting of 10 files above an 8 MB memory guard and 7 that failed initial YAML parsing. The remaining 1,953 descriptions are 1,846 OpenAPI 3.0 from 468 providers and 107 OpenAPI 3.1 from 11 providers.

APIs.guru brings real strengths, including version histories for 56 APIs and 62,759 embedded examples across 776 descriptions. Its limitation is its composition. Because 94.5\% of descriptions are OpenAPI 3.0, 3.1 comes from only 11 providers, and every description is a single bundled file, APIs.guru cannot show how tools handle 3.1 constructs (type arrays, \texttt{const}, \texttt{prefixItems}, \texttt{\$id}) or cross-file \texttt{\$ref} resolution.

\subsection{GitHub}\label{sec:3.2}

\begin{figure}[tbp]
\centering
\includegraphics[width=0.90\textwidth]{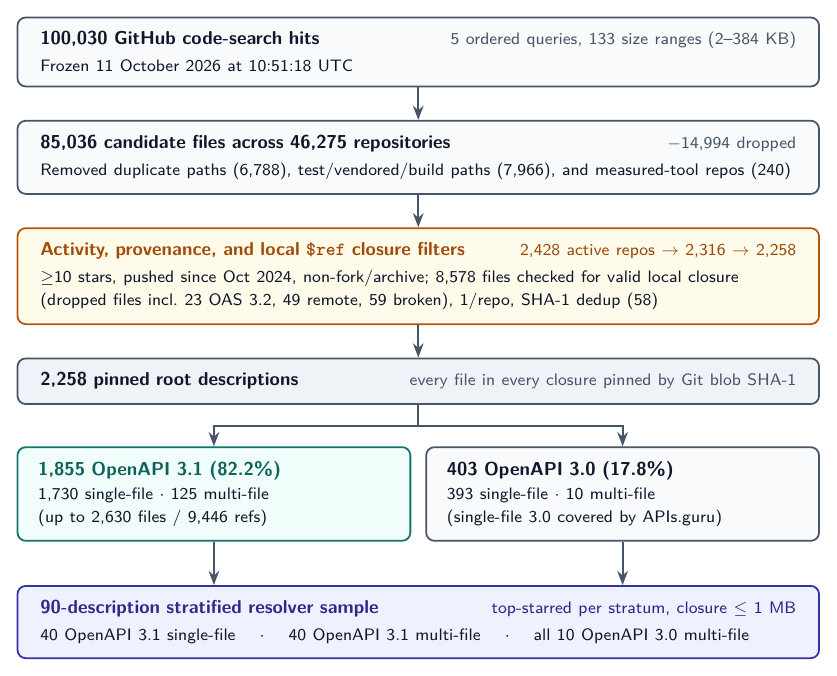}
\caption{Filtering 100,030 GitHub search hits yields 2,258 pinned descriptions (82.2\% OpenAPI 3.1, 135 multi-file) and a 90-description stratified sample.}
\label{fig:2}
\par\vspace{3pt}
\begin{minipage}{\textwidth}\scriptsize\raggedright\color{codecomment}
Queries in order: \texttt{"openapi: 3.1" paths extension:yml}, \texttt{"openapi: 3.1" paths extension:yaml}, \texttt{openapi paths filename:openapi extension:json}, \texttt{openapi paths filename:openapi extension:yaml}, and \texttt{openapi paths filename:openapi extension:yml}. Alongside the 23 OpenAPI 3.2.0, 49 remote-\texttt{\$ref}, and 59 broken-external-\texttt{\$ref} files shown above, checks on the 8,578 candidate files dropped 76 unparseable files, 165 with no operations, 121 other non-3.0/3.1 files, and 47 belonging to another description; one-per-repo selection set aside 5,722 additional candidates (full counts in \texttt{study/data/github-summary.json}).
\end{minipage}
\end{figure}

To close those two gaps, an automated harvest ran five GitHub code-search queries in order, recursively bisecting file size across 2 KB to 384 KB (\texttt{size:low..high}) to stay under GitHub's 1,000-result cap (Figure~\ref{fig:2}). Frozen on 11 October 2026 across 133 completed size ranges (both OpenAPI 3.1 YAML queries finished, while the three \texttt{filename:openapi} queries were partial), the harvest returned 100,030 hits.

An automated filtering pipeline narrowed those 100,030 hits to self-contained production descriptions. After removing duplicate paths, test or vendored fixtures, and repositories owned by measured tools, the pipeline kept active, non-archived, non-fork, non-mirror repositories with at least 10 stars pushed on or after 11 October 2024. At each repository's pinned default-branch commit, every surviving file had to declare OpenAPI 3.0 or 3.1, define at least one operation under \texttt{paths}, avoid remote \texttt{\$ref} targets, and form a complete, parseable local file closure (the set of local files reachable through \texttt{\$ref} from the root). Retaining at most one root description per repository (most operations, then shortest path) and deduplicating identical root blob SHA-1s yielded 2,258 root descriptions (2.7\% of candidate files):

\begin{itemize}[leftmargin=1.6em,itemsep=2.5pt,topsep=3pt]

  \item \textbf{1,855 OpenAPI 3.1} (1,730 single-file, 125 multi-file), and

  \item \textbf{403 OpenAPI 3.0} (393 single-file, 10 multi-file).

\end{itemize}

Multi-file layouts are where a relative \texttt{\$ref} changes base URI at every file boundary (Section~\ref{sec:2.1}), and the 135 multi-file GitHub descriptions stress that path at production scale. Together they span 12,339 files and 66,537 cross-file \texttt{\$ref}s (65,598 in OpenAPI 3.1 and 939 in OpenAPI 3.0), reaching 2,630 files and 9,446 cross-file references in a single API (\texttt{HewlettPackard/\allowbreak{}morpheus-\allowbreak{}openapi}). Even within the 90-description resolver sample capped at 1 MB per closure, multi-file layouts reach 465 files (\texttt{unkeyed/\allowbreak{}unkey}) and 2,821 cross-file references (\texttt{cloudfoundry/\allowbreak{}cloud\_\allowbreak{}controller\_\allowbreak{}ng}).

To pin the corpus without redistributing third-party repositories, a manifest records the Git blob SHA-1 of every file in each closure. Section~\ref{sec:8} reports the independent re-fetch verification of that manifest.

\begin{table}[tbp]
\centering
\caption{\textbf{Corpus composition.} APIs.guru supplies single-file 3.0 scale and version histories, while GitHub supplies OpenAPI 3.1 and multi-file closures.}
\label{tab:1}
\footnotesize
\setlength{\tabcolsep}{6pt}
\renewcommand{\arraystretch}{1.22}
\begin{tabularx}{\textwidth}{@{}>{\raggedright\arraybackslash}X r r@{}}
\toprule
\textbf{Metric} & \textbf{APIs.guru (\texttt{f04b8d0})} & \textbf{GitHub (SHA-1 manifest)} \\
\midrule
Candidates & 1,970 files & 100,030 hits / 85,036 files \\
\rowcolor{sumrow} \textbf{Descriptions analyzed} & \textbf{1,953} & \textbf{2,258} \\
OpenAPI 3.0 & 1,846 (468 providers) & 403 \\
OpenAPI 3.1 & \cellcolor{c1low}107 (11 providers) & \cellcolor{c1high}\textbf{1,855} \\
Multi-file & \textcolor{zerotxt}{0} & \cellcolor{c1mid}135 (up to 2,630 files; 465 in sample) \\
Recursive component schemas & 176 (9.0\%) & \textcolor{mutedtxt}{not measured$^{*}$} \\
Own examples checked against own schemas & 62,759 (776 descriptions) & 48,777 (1,315 descriptions) \\
Resolver differential sample & 367 descriptions & 90 descriptions (stratified) \\
Python client generation & 62 of 367 sampled & 5 of 90 sampled (85 lacked root component examples)$^{\dagger}$ \\
Consecutive version pairs & 123 (56 APIs) & \textcolor{mutedtxt}{not applicable} \\
\bottomrule
\end{tabularx}
\par\vspace{3pt}
\begin{minipage}{\textwidth}\scriptsize\raggedright\color{codecomment}
$^{*}$Recursive component schemas were tabulated statically on APIs.guru. GitHub cycle encounters during resolution are reported in Section~\ref{sec:5.1}.\\
$^{\dagger}$A targeted Python codegen reproduction for \texttt{sailpoint-\allowbreak{}oss/\allowbreak{}api-\allowbreak{}specs} is reported separately in Section~\ref{sec:5.4}.
\end{minipage}
\end{table}

\subsection{The samples}\label{sec:3.3}

On APIs.guru, the resolver differential took every OpenAPI 3.1 description and one OpenAPI 3.0 description per provider (the alphabetically last version directory), restricted to files under 1 MB with at least one example accepted by the reference validator. That yielded 367 descriptions in all (100 of 107 OpenAPI 3.1 plus 267 OpenAPI 3.0).

On GitHub, running five resolvers across all 2,258 descriptions and their file closures is affordable, but inspecting disagreeing schemas by hand to define and verify rewrite classes is not. I therefore drew a stratified sample of 90 GitHub descriptions made up of 40 OpenAPI 3.1 single-file, 40 OpenAPI 3.1 multi-file, and all 10 OpenAPI 3.0 multi-file descriptions. Within each stratum, descriptions whose total closure size was at most 1 MB were ranked by GitHub star count descending (ties broken alphabetically by repository name). OpenAPI 3.0 single-file descriptions were omitted because APIs.guru already covers them 1,846 times over.

\section{Method}\label{sec:4}

This study combines two complementary instruments: automated corpus-scale differential testing across 4,211 public descriptions (RQ1--RQ6) and \texttt{oas-\allowbreak{}bench}~\cite{ref3}, a 40-case conformance bench of minimal descriptions (15 \texttt{resolve} and 12 \texttt{codegen} normative cases plus 13 \texttt{diff} cases derived from schema containment in Section~\ref{sec:2.3}, each citing verbatim OpenAPI, JSON Schema, RFC 6901, or RFC 3986 text). Corpus runs measure high-frequency drift at scale, while minimal probes expose low-frequency or cycle-masked defects that embedded examples rarely exercise. Defects surfaced by minimal probes are measured back on public APIs (Section~\ref{sec:6}) and codified as new probe cases (\texttt{dif-\allowbreak{}011} to \texttt{dif-\allowbreak{}013}), while corpus discoveries are added to \texttt{oas-\allowbreak{}bench} as permanent regression fixtures (\texttt{res-\allowbreak{}010} to \texttt{res-\allowbreak{}015}, \texttt{gen-\allowbreak{}012}).

Automated Python scripts (\texttt{study/\allowbreak{}} in \texttt{oas-\allowbreak{}bench}~\cite{ref3}) produced every corpus measurement, covering harvesting and filtering, hash verification, construct counting, own-example validation (111,536 checks across both corpora), execution of the five resolvers, counterfactual re-validation, Python client generation, and version-pair diff runs. Manual inspection entered at four points only, namely defining the five attribution classes from disagreeing schemas, classifying Python client load failures, classifying breaking-change disagreements, and verifying newly reported Stripe breaking changes.

\subsection{Research questions}\label{sec:4.1}

\begin{itemize}[leftmargin=1.6em,itemsep=2.5pt,topsep=3pt]

  \item \textbf{RQ1 (prevalence).} How often do public descriptions use the constructs whose meaning differs between 3.0 and 3.1, or that stress cross-file resolution?

  \item \textbf{RQ2 (self-consistency).} How often do a description's own examples fail its own schemas? This is the floor for any example-based oracle.

  \item \textbf{RQ3 (resolver agreement).} Do resolvers agree, behaviorally, on what each schema admits?

  \item \textbf{RQ4 (attribution).} When a resolver disagrees, which specific rewrite in its output is responsible?

  \item \textbf{RQ5 (generated clients).} Do generated Python clients load the description's own examples?

  \item \textbf{RQ6 (breaking changes).} Do breaking-change detectors agree on consecutive versions of real APIs, and when they disagree, about what?

\end{itemize}

\subsection{Construct prevalence (RQ1)}\label{sec:4.2}

Each description was walked once, after loading and before any tool touched it, counting Schema Objects that use \texttt{nullable}, type arrays (with and without \texttt{"null"}), \texttt{oneOf}, \texttt{const}, \texttt{discriminator}, \texttt{prefixItems}, \texttt{\$id}, and \texttt{\$ref} with sibling constraint keywords. On APIs.guru, the walker also counts recursive component schemas (any component under \texttt{/\allowbreak{}components/\allowbreak{}schemas} that reaches itself through internal \texttt{\$ref} edges).

To identify where leftover \texttt{nullable: true} usage in active GitHub 3.1 descriptions originates (Section~\ref{sec:5.1}), a deterministic priority classifier inspects each pinned root document in fixed order. It checks \texttt{drf-\allowbreak{}spectacular} markers first (\texttt{Paginated*} schemas with \texttt{count}/\texttt{next}/\texttt{previous}/\texttt{results}, \texttt{Patched*} schemas with \texttt{\_retrieve}/\allowbreak{}\texttt{\_partial\_update}, \texttt{x-spec-\allowbreak{}enum-id}, or \texttt{drf-\allowbreak{}spectacular}), followed by \texttt{protoc-\allowbreak{}gen-\allowbreak{}connect-\allowbreak{}openapi}, \texttt{connect-\allowbreak{}openapi}, or \texttt{Connect-\allowbreak{}Protocol-\allowbreak{}Version}, then commercial SDK or docs vendor extensions (\texttt{x-speakeasy}, \texttt{x-fern-}, \texttt{x-stainless}, \texttt{x-stoplight}, \texttt{x-oaiMeta}), and finally FastAPI (\texttt{HTTPValidationError} and \texttt{ValidationError} component schemas). Any remaining description is classified as mixed if it also contains a null-bearing type array, or as unattributed otherwise.

\subsection{Examples against their own schemas (RQ2)}\label{sec:4.3}

Every example instance attached to a schema was validated against that schema, in the unmodified description, using the reference validator (Section~\ref{sec:4.8}) in the dialect selected by the \texttt{openapi} field, with no \texttt{format\_checker} attached (leaving \texttt{format} as annotation-only, matching the JSON Schema 2020-12 default). Examples were extracted from schema-level \texttt{example} and \texttt{examples} keywords, as well as \texttt{example} and named \texttt{examples.<key>.value} entries (following \texttt{\$ref}s on Example Objects) on enclosing media types, parameters, and headers. Extraction was capped at 200 examples per description in walk order (entering each schema object once to terminate cycles), with a 1-second per-instance validation timeout so catastrophic regex backtracking, non-Python ECMA-262 patterns, or malformed schemas count as unevaluated rather than stalling the run.

A rejected example is either an authoring error or a schema that does not mean what its author thinks. Either way, it is a fixed point that the differential oracle takes as given. The reference verdict for that instance is ``reject'', and a tool whose output accepts it is the one that disagrees.

\subsection{Behavioral resolver differential (RQ3)}\label{sec:4.4}

Each of five resolvers~\cite{ref14} was asked to produce its resolved view of a description in an isolated environment through its standard, unmodified entry point: \texttt{@redocly/\allowbreak{}openapi-\allowbreak{}core} via \texttt{bundle()} (inlining external files while keeping internal \texttt{\$ref}s), \texttt{@apidevtools/\allowbreak{}swagger-\allowbreak{}parser} and \texttt{@readme/\allowbreak{}openapi-\allowbreak{}parser} via \texttt{dereference()} with \texttt{dereference.circular: "ignore"} (so cyclic outputs serialize to JSON), \texttt{prance} via \texttt{ResolvingParser} (\texttt{backend="openapi-spec-validator"}, \texttt{strict=False}, default recursion limit of 1), and \texttt{openapi-\allowbreak{}generator} with its \texttt{openapi} output generator (\texttt{-g openapi -{}-skip-\allowbreak{}validate-\allowbreak{}spec}, which re-serializes the internal model after the generator's normalizer has run).

I did not compare the five outputs as text. Two resolvers can legitimately produce different trees for the same description (inlining versus keeping a component table, key order, added metadata). Instead, for every example instance from Section~\ref{sec:4.3}, a behavioral judge located the schema at the same JSON Pointer in each tool's output and validated the instance against it with the reference validator (Figure~\ref{fig:3}). A \textbf{disagreement} is any instance where a tool's output yields a different accept/reject verdict from the reference verdict on the original description, whether a false rejection (the output is over-constrained) or a false acceptance (a constraint was dropped). A \textbf{tool failure} is a description the tool could not resolve at all, whatever the cause. Those are reported separately, with causes where known, and excluded from the verdict count.

The reference verdict comes from \texttt{oas-\allowbreak{}bench}'s validator (\texttt{DocumentValidator}) applied to the original, unresolved description. Single-file APIs.guru descriptions are registered under a synthetic base URI (\texttt{urn:oasbench:document}). Multi-file GitHub descriptions register the root file and every file in its closure in a \texttt{referencing.Registry} under their \texttt{file://} URIs so relative \texttt{\$ref}s resolve locally without network access. Every subschema declaring an absolute \texttt{\$id} (containing \texttt{://}) is also registered under that URI, and validation starts from the nearest enclosing absolute \texttt{\$id} resource. On multi-file descriptions, each example is tracked by its logical pointer from the root as if every \texttt{\$ref} were expanded, and parameters are matched by \texttt{(name, in)} rather than list index because some tools reorder parameters. The reference is therefore itself a resolver, and agreement with it is agreement with a sixth implementation (Section~\ref{sec:8}).

One complication arose in OpenAPI 3.0 mode, where the reference validator (\texttt{openapi-\allowbreak{}schema-\allowbreak{}validator 0.9.0}) applied sibling keywords next to \texttt{\$ref} even though 3.0 says to ignore them. The judge compensates by stripping sibling keywords beside \texttt{\$ref} before validating 3.0 schemas. That defect is itself one of the upstream patches in Section~\ref{sec:6}.

\subsection{Counterfactual attribution (RQ4)}\label{sec:4.5}

\begin{figure}[tbp]
\centering
\includegraphics[width=0.92\textwidth]{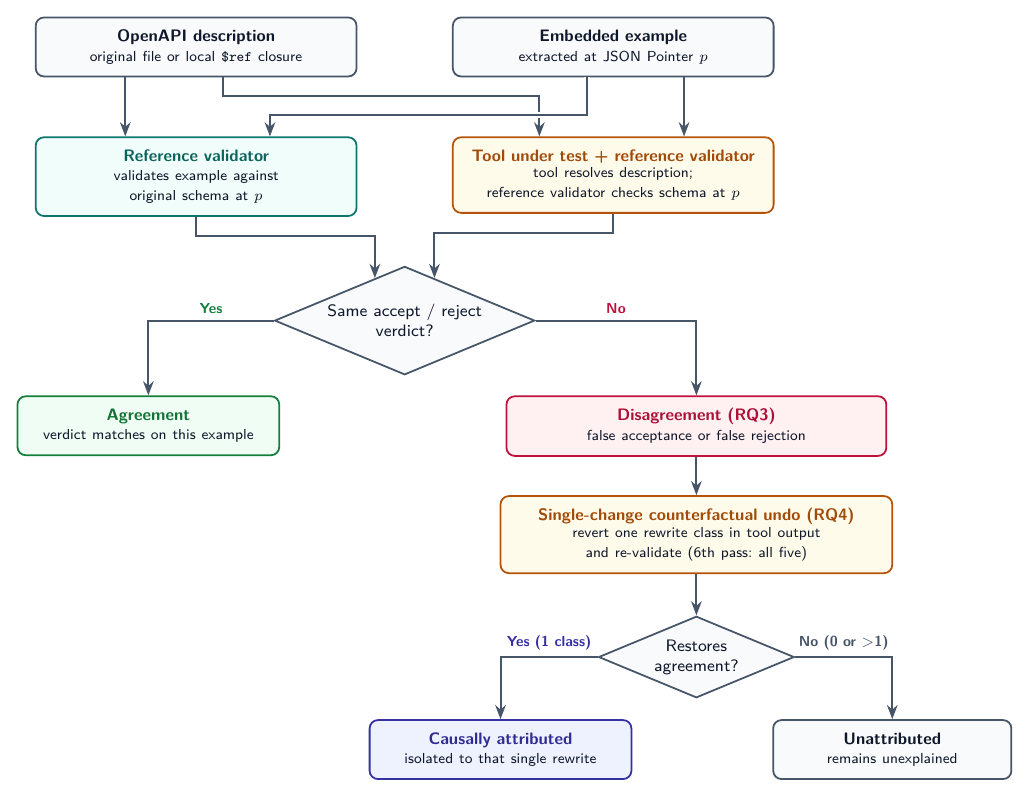}
\caption{Behavioral judging compares reference and tool verdicts on each example at the same pointer; single-change counterfactual undo then isolates the rewrite behind each disagreement.}
\label{fig:3}
\end{figure}

A disagreement tells you a tool's output means something different. It does not tell you why. For the one tool that disagreed, I inspected the differing schemas between its output and the original description to define five structural rewrite classes, then implemented a targeted heuristic inverse transform for each class. For every disagreeing instance, each transform rewrote a copy of the tool's output directly without reading the original schema during the undo pass (restoring \texttt{type: object} on typeless schemas with \texttt{properties}, removing \texttt{type: object} from bare schemas with no object-shape keywords, wrapping \texttt{nullable: true} in \texttt{anyOf} with \texttt{type: "null"}, converting boolean exclusive bounds back to numeric form, or dropping \texttt{allOf} members whose \texttt{oneOf} is empty as a relaxation), leaving everything else as the tool produced it, and re-ran the judge (Figure~\ref{fig:3}). A sixth pass applied all five inverse transforms together to test for interacting mutations. If undoing exactly one class restored agreement with the reference, the disagreement was causally attributed to that class. Otherwise it stayed unattributed. This rule is deliberately conservative because it never credits a mutation that is merely present near a disagreement. In spirit it is the single-change isolation of delta debugging~\cite{ref15}, applied to a tool's output rather than its input.

\subsection{Generated clients (RQ5)}\label{sec:4.6}

To test whether Stage 2 defects survive into generated code, I generated a Python client with \texttt{openapi-\allowbreak{}generator 7.26.0} (\texttt{-{}-skip-\allowbreak{}validate-\allowbreak{}spec}), imported it, and passed up to 50 valid component examples per description to the generated model's \texttt{from\_dict}. A description qualified if it had valid examples attached directly to root \texttt{/\allowbreak{}components/\allowbreak{}schemas/\allowbreak{}<Name>} definitions that generate a Python class (\texttt{properties}, \texttt{allOf}, \texttt{oneOf}, \texttt{anyOf}, \texttt{enum}, or \texttt{type: object}). A failure is a client that does not generate, does not import, or raises while loading a component example. Each raised example was classified by hand as a generator defect or as an authoring error or specification gray area.

\subsection{Breaking-change agreement (RQ6)}\label{sec:4.7}

APIs.guru keeps multiple versions of many APIs. For the 56 APIs whose version directories use plain numeric identifiers (\texttt{\textasciicircum{}v?\textbackslash{}d+(\textbackslash{}.\textbackslash{}d+)*\$}, so version ordering is unambiguous), I formed every consecutive pair (123 pairs) and ran \texttt{oasdiff 1.33.0} (\texttt{breaking}) and \texttt{openapi-\allowbreak{}changes 0.2.12} (built on \texttt{pb33f/\allowbreak{}libopenapi}), both in default mode, on each. The comparison checks the binary verdict of whether an upgrade contains at least one breaking change. For each disagreement I read both tools' reports and classified the cause.

\subsection{Tool versions and date}\label{sec:4.8}

All corpus results were scored on \textbf{11 October 2026} against \texttt{@redocly/\allowbreak{}openapi-\allowbreak{}core 2.62.1}, \texttt{@apidevtools/\allowbreak{}swagger-\allowbreak{}parser 13.1.0}, \texttt{@readme/\allowbreak{}openapi-\allowbreak{}parser 9.1.0}, \texttt{prance 26.7.19.0}, \texttt{openapi-\allowbreak{}generator 7.26.0}, \texttt{oasdiff 1.33.0}, and \texttt{openapi-\allowbreak{}changes 0.2.12}~\cite{ref14}. The reference validator was \texttt{jsonschema 4.26.0} with \texttt{openapi-\allowbreak{}schema-\allowbreak{}validator 0.9.0} and \texttt{referencing 0.37.0}. Later investigation of the breaking-change findings used \texttt{openapi-\allowbreak{}changes 0.2.13} (bundling \texttt{libopenapi v0.41.6}) and \texttt{libopenapi} \texttt{main}. The YAML fix in Section~\ref{sec:6.2} was validated by loading the corpus through \texttt{kin-\allowbreak{}openapi v0.149.0}.

\section{Results}\label{sec:5}

Three patterns dominate across the six research questions. Active OpenAPI 3.1 usage on GitHub diverges sharply from APIs.guru (including widespread leftover \texttt{nullable: true}), \texttt{openapi-\allowbreak{}generator} is the sole resolver with behavioral drift because it down-converts 3.1 schemas into 3.0 vocabulary under a 3.1 header, and breaking-change detectors diverge on a third of readable version pairs strictly over policy. (All percentages are recomputed from numerator and denominator and rounded to one decimal place.)

\subsection{RQ1: Constructs in the wild}\label{sec:5.1}

\begin{figure}[tbp]
\centering
\includegraphics[width=\textwidth]{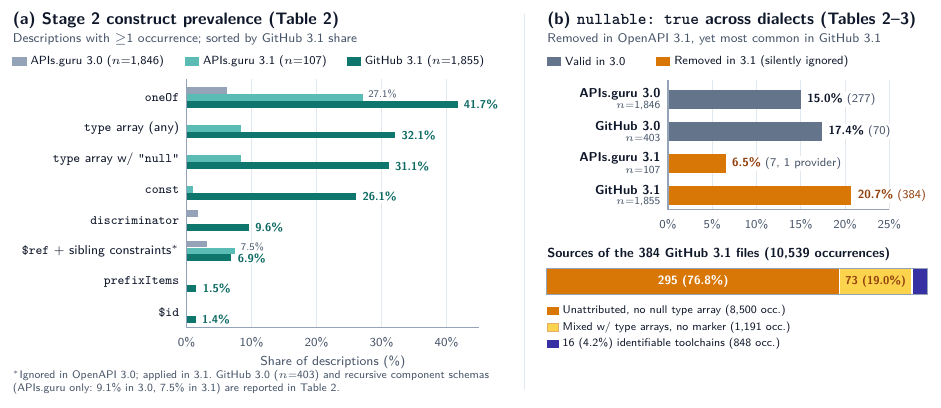}
\caption{OpenAPI 3.1 constructs are common on active GitHub repositories yet scarce in APIs.guru (a), and the removed \texttt{nullable: true} keyword appears more often in GitHub 3.1 (20.7\%) than in either 3.0 corpus (b).}
\label{fig:4}
\end{figure}

The GitHub 3.1 corpus looks like a different language from APIs.guru 3.0 (Table~\ref{tab:2} and Figure~\ref{fig:4}). Type arrays appear in a third of descriptions, \texttt{const} in a quarter, \texttt{oneOf} in two fifths, and \texttt{\$id} in 26 descriptions where APIs.guru has none. A tool validated only on APIs.guru has not been validated on 3.1.

\begin{table}[tbp]
\centering
\caption{\textbf{Construct prevalence.} OpenAPI 3.1 constructs and leftover \texttt{nullable: true} are widespread on GitHub but scarce or absent in APIs.guru (descriptions with at least one occurrence).}
\label{tab:2}
\footnotesize
\setlength{\tabcolsep}{5pt}
\renewcommand{\arraystretch}{1.22}
\begin{tabularx}{\textwidth}{@{}X r r r r@{}}
\toprule
\textbf{Construct} & \textbf{APIs.guru 3.0} & \textbf{APIs.guru 3.1} & \textbf{GitHub 3.0} & \textbf{GitHub 3.1} \\
 & \textcolor{mutedtxt}{($n = 1{,}846$)} & \textcolor{mutedtxt}{($n = 107$)} & \textcolor{mutedtxt}{($n = 403$)} & \textcolor{mutedtxt}{($n = 1{,}855$)} \\
\midrule
\texttt{nullable: true} & \cellcolor{c1mid}277 (15.0\%) & \cellcolor{t1low}7 (6.5\%) & \cellcolor{c1mid}70 (17.4\%) & \cellcolor{t1high}\textbf{384 (20.7\%)} \\
\texttt{type} array including \texttt{"null"}$^{*}$ & \textcolor{zerotxt}{0 (0.0\%)} & \cellcolor{c1low}9 (8.4\%) & \cellcolor{t1low}3 (0.7\%) & \cellcolor{c1high}\textbf{577 (31.1\%)} \\
\texttt{type} array (any)$^{*\dagger}$ & \textcolor{zerotxt}{0 (0.0\%)} & \cellcolor{c1low}9 (8.4\%) & \cellcolor{t1low}3 (0.7\%) & \cellcolor{c1high}\textbf{596 (32.1\%)} \\
\texttt{\$ref} with sibling constraint keywords & \cellcolor{t1low}57 (3.1\%) & \cellcolor{c1low}8 (7.5\%) & \cellcolor{t1low}6 (1.5\%) & \cellcolor{c1low}128 (6.9\%) \\
Recursive component schema & \cellcolor{c1low}168 (9.1\%) & \cellcolor{c1low}8 (7.5\%) & \textcolor{mutedtxt}{not measured} & \textcolor{mutedtxt}{not measured} \\
\texttt{discriminator} & \cellcolor{c1low}33 (1.8\%) & \textcolor{zerotxt}{0 (0.0\%)} & \cellcolor{c1low}7 (1.7\%) & \cellcolor{c1low}179 (9.6\%) \\
\texttt{oneOf}$^{\dagger}$ & \cellcolor{c1low}114 (6.2\%) & \cellcolor{c1high}29 (27.1\%) & \cellcolor{c1low}35 (8.7\%) & \cellcolor{c1high}\textbf{773 (41.7\%)} \\
\texttt{const} & \textcolor{zerotxt}{0 (0.0\%)} & \cellcolor{c1low}1 (0.9\%) & \textcolor{zerotxt}{0 (0.0\%)} & \cellcolor{c1high}\textbf{484 (26.1\%)} \\
\texttt{prefixItems} & \textcolor{zerotxt}{0 (0.0\%)} & \textcolor{zerotxt}{0 (0.0\%)} & \textcolor{zerotxt}{0 (0.0\%)} & \cellcolor{c1low}28 (1.5\%) \\
\texttt{\$id} & \textcolor{zerotxt}{0 (0.0\%)} & \textcolor{zerotxt}{0 (0.0\%)} & \textcolor{zerotxt}{0 (0.0\%)} & \cellcolor{c1low}26 (1.4\%) \\
\bottomrule
\end{tabularx}
\par\vspace{3pt}
\begin{minipage}{\textwidth}\scriptsize\raggedright\color{codecomment}
Cell shading: \swatch{c1low}\,valid $>$0--9.9\% \quad \swatch{c1mid}\,10--24.9\% \quad \swatch{c1high}\,$\ge$25\% \quad \swatch{t1low}\,/\,\swatch{t1high}\,invalid, removed, or ignored keyword for that OpenAPI version (OpenAPI 3.0 ignores extra properties on Reference Objects).\\
$^{*}$Three GitHub 3.0 descriptions use type arrays, which OpenAPI 3.0 does not allow.\\
$^{\dagger}$On APIs.guru, \texttt{study/document.py} computes \texttt{type\_array} and \texttt{oneof} on commit \texttt{f04b8d0}, though \texttt{study/report.py} omits both rows from its default summary table.
\end{minipage}
\end{table}

\texttt{nullable: true} survives the move to 3.1. On GitHub it appears in 20.7\% of 3.1 descriptions (where the keyword no longer exists), exceeding both GitHub 3.0 (17.4\%) and APIs.guru 3.0 (15.0\%). Across GitHub 3.1, 384 descriptions carry 10,539 occurrences (on APIs.guru, all 7 affected 3.1 descriptions and 195 occurrences belong to one provider, \texttt{codat.io}, with 100 in \texttt{accounting}, which exceeds the 1 MB sample cutoff, plus 95 across six sibling services). Within those 384 GitHub files, 76 (19.8\%, carrying 1,422 occurrences, 13.5\%) mix \texttt{nullable: true} with null-bearing type arrays in one file, while 308 (80.2\%, carrying 9,117 occurrences, 86.5\%) declare \texttt{openapi: 3.1.0} through \texttt{3.1.3} (293 at \texttt{3.1.0}, 13 at \texttt{3.1.1}, 1 at \texttt{3.1.2}, and 1 declaring the unreleased patch string \texttt{3.1.3}; OpenAPI's latest 3.1 release is \texttt{3.1.2}) with no null-bearing type array at all. Because this partition checks type arrays only (not \texttt{anyOf}/\texttt{oneOf} branches containing \texttt{type: "null"}, which generators such as Pydantic v2 and Zod emit by default), a subset of those 308 also uses combinator-style 3.1 nullability. Wherever no combinator branch supplies \texttt{null}, a 3.1 validator treats those fields as non-nullable (Section~\ref{sec:2.2}), and the official 3.1 schema raises no error (Section~\ref{sec:7.1}).

Within this YAML-heavy GitHub harvest, the priority classifier from Section~\ref{sec:4.2} shows that over three quarters of the 384 files trace to no identifiable toolchain (Table~\ref{tab:3}). The unattributed residual group holds 295 descriptions (76.8\%, 8,500 occurrences) with neither a generator marker nor a null-bearing type array. Because git commit history was not inspected, this group is a residual category consistent with unmigrated 3.0-to-3.1 upgrades or unflagged generators rather than a verified edit history. Another 73 descriptions (19.0\%) mix both syntaxes without tool markers, while 16 descriptions (4.2\%) match identifiable pipelines (\texttt{drf-\allowbreak{}spectacular}, FastAPI, commercial SDK/docs pipelines, and \texttt{protoc-\allowbreak{}gen-\allowbreak{}connect-\allowbreak{}openapi}). Together, the unattributed, commercial-pipeline, FastAPI, and Protobuf groups account for the 308 descriptions without null-bearing type arrays, while the mixed and \texttt{drf-\allowbreak{}spectacular} groups account for the 76 mixed ones.

\begin{table}[tbp]
\centering
\caption{\textbf{Sources of leftover \texttt{nullable: true} in GitHub 3.1.} Over three quarters (76.8\%) of affected files are unattributed without a null-bearing type array, while 19.0\% mix both syntaxes without tool markers and 4.2\% trace to specific toolchains (384 descriptions, 10,539 occurrences; per-repo count in parentheses).}
\label{tab:3}
\scriptsize
\setlength{\tabcolsep}{4.5pt}
\renewcommand{\arraystretch}{1.24}
\begin{tabularx}{\textwidth}{@{}>{\raggedright\arraybackslash}p{4.7cm} r r >{\raggedright\arraybackslash}X@{}}
\toprule
\textbf{Source} & \textbf{Descriptions} & \textbf{Occurrences} & \textbf{Representative repositories} \\
\midrule
Unattributed (no tool marker or null-bearing type array) & \cellcolor{t1high}\textbf{295 (76.8\%)} & \cellcolor{t1high}\textbf{8,500 (80.7\%)} & \texttt{autobrr/qui} (101), \texttt{triggerdotdev/trigger.dev} (66), \texttt{ToolJet/ToolJet} (47) \\
Mixed: type arrays and residual \texttt{nullable} without tool markers & \cellcolor{t1mid}73 (19.0\%) & \cellcolor{t1mid}1,191 (11.3\%) & \texttt{maximhq/bifrost} (119), \texttt{Difegue/LANraragi} (10), \texttt{dgtlmoon/changedetection.io} (1) \\
Commercial SDK or docs pipelines (\texttt{x-speakeasy}, \texttt{x-fern-}, \texttt{x-stainless}, \texttt{x-stoplight}, \texttt{x-oaiMeta}) & \cellcolor{t1low}6 (1.6\%) & \cellcolor{t1low}322 (3.1\%) & \texttt{wso2/carbon-apimgt} (135), \texttt{BodhiSearch/BodhiApp} (21), \texttt{airbytehq/airbyte-platform} (11) \\
FastAPI custom schema extensions and Pydantic v1/v2 hybrids & \cellcolor{t1low}6 (1.6\%) & \cellcolor{t1low}284 (2.7\%) & \texttt{humanlayer/agentcontrolplane} (46), \texttt{BasedHardware/omi} (17), \texttt{NVIDIA-NeMo/nemo-helix} (16) \\
\texttt{drf-spectacular} pagination and type-hint paths & \cellcolor{t1low}3 (0.8\%) & \cellcolor{t1low}231 (2.2\%) & \texttt{pokepc/dataset} (127), \texttt{PokeAPI/\allowbreak{}pokeapi} (100), \texttt{realsuayip/asu} (4) \\
Protobuf-to-OpenAPI generator (\texttt{protoc-gen-connect-openapi}) & \cellcolor{t1low}1 (0.3\%) & \cellcolor{t1low}11 (0.1\%) & \texttt{grafana/pyroscope} (11) \\
\midrule
\rowcolor{sumrow} \textbf{Total} & \textbf{384} & \textbf{10,539} & \\
\bottomrule
\end{tabularx}
\par\vspace{3pt}
\begin{minipage}{\textwidth}\scriptsize\raggedright\color{codecomment}
Cell shading: \swatch{t1low}\,$<$10\% \quad \swatch{t1mid}\,10--24.9\% \quad \swatch{t1high}\,$\ge$25\% of column total. Rounded percentages sum to 100.1\% in both columns.
\end{minipage}
\end{table}

Recursion is common rather than exotic. In APIs.guru, 176 of 1,953 descriptions (9.0\%, made up of 168 in 3.0 and 8 in 3.1) contain at least one recursive component schema. In the resolver runs, \texttt{prance} hits its default recursion limit of 1 on 29 of 367 sampled APIs.guru descriptions (7.9\%) and 16 of 90 sampled GitHub descriptions (17.8\%). Any tool whose cycle handling has a document-wide side effect will misbehave on a large share of real descriptions. Section~\ref{sec:6.1} shows one that did.

\rqanswer{RQ1}{OpenAPI 3.1 features (type arrays in 32.1\%, \texttt{const} in 26.1\%, \texttt{\$id} in 1.4\%) are routine on active GitHub APIs yet scarce in APIs.guru, recursive schemas are common in both corpora, and 20.7\% of active GitHub 3.1 descriptions still carry the removed \texttt{nullable: true} keyword.}

\subsection{RQ2: Examples against their own schemas}\label{sec:5.2}

Authors' own examples frequently fail their own schemas (Table~\ref{tab:4}). On APIs.guru, 8.4\% of checked examples are rejected across nearly three fifths of example-bearing descriptions, with OpenAPI 3.1 worst at 13.1\%. The active GitHub corpus is roughly twice as clean at 4.6\% across a quarter of example-bearing descriptions, with 3.0 and 3.1 failing at almost the same rate.

\begin{table}[tbp]
\centering
\caption{\textbf{Example self-consistency.} Embedded examples fail their own schemas in 8.4\% of APIs.guru checks (59.8\% of example-bearing descriptions) and 4.6\% of GitHub checks (24.3\% of example-bearing descriptions).}
\label{tab:4}
\footnotesize
\setlength{\tabcolsep}{4.5pt}
\renewcommand{\arraystretch}{1.22}
\begin{tabularx}{\textwidth}{@{}X r r r r r@{}}
\toprule
\textbf{Subset} & \textbf{Examples$^{*}$} & \textbf{Rejected} & \textbf{Rate} & \textbf{Example-bearing} & \textbf{With $\ge$1 rejection} \\
\midrule
APIs.guru 3.0 & 55,830 & 4,366 & \cellcolor{t1mid}7.8\% & 675 & \cellcolor{t1high}413 (61.2\%) \\
APIs.guru 3.1 & 6,929 & 908 & \cellcolor{t1high}\textbf{13.1\%} & 101 & \cellcolor{t1high}51 (50.5\%) \\
\rowcolor{sumrow} \textbf{APIs.guru total} & \textbf{62,759} & \textbf{5,274} & \textbf{8.4\%} & \textbf{776} & \textbf{464 (59.8\%)} \\
\midrule
GitHub 3.0 & 1,917 & 85 & \cellcolor{t1low}4.4\% & 181 & \cellcolor{t1low}30 (16.6\%) \\
GitHub 3.1 & 46,860 & 2,179 & \cellcolor{t1low}4.7\% & 1,134 & \cellcolor{t1mid}289 (25.5\%) \\
\rowcolor{sumrow} \textbf{GitHub total} & \textbf{48,777} & \textbf{2,264} & \textbf{4.6\%} & \textbf{1,315} & \textbf{319 (24.3\%)} \\
\bottomrule
\end{tabularx}
\par\vspace{3pt}
\begin{minipage}{\textwidth}\scriptsize\raggedright\color{codecomment}
Cell shading (\swatch{t1low}\,/\,\swatch{t1mid}\,/\,\swatch{t1high}) is scaled relative to each column (low, medium, high rejection share).\\
$^{*}$The APIs.guru 3.0 total (55,830) includes 29 unevaluated examples (0 in 3.1), whereas the GitHub totals (1,917 and 46,860) count evaluated examples only (excluding 5 in 3.0 and 62 in 3.1). Including unevaluated examples shifts only the rounded GitHub 3.1 rate (4.6\% instead of 4.7\%, moving from 4.650\% to 4.644\%), while all other rates round identically.
\end{minipage}
\end{table}

These rejected examples become must-reject instances in the differential, and they matter because 29 of the 35 APIs.guru disagreements in Section~\ref{sec:5.3} are invalid examples that a tool's output wrongly accepted.

\rqanswer{RQ2}{Embedded examples fail their own schemas in 8.4\% of APIs.guru checks and 4.6\% of GitHub checks, supplying a substantial pool of must-reject probes for the behavioral oracle.}

\subsection{RQ3: Resolver agreement}\label{sec:5.3}

Four of five resolvers never disagreed with the reference on any description they could resolve. The fifth, \texttt{openapi-\allowbreak{}generator 7.26.0}, disagreed on 168 examples across 24 descriptions while exiting cleanly on all 24 (Table~\ref{tab:5}).

\begin{table}[tbp]
\centering
\caption{\textbf{Behavioral resolver agreement.} Four of five resolvers produce zero verdict disagreements on every example they resolve, while \texttt{openapi-generator 7.26.0} produces 168 disagreements across 24 descriptions despite exiting cleanly on all 24.}
\label{tab:5}
\scriptsize
\setlength{\tabcolsep}{4pt}
\renewcommand{\arraystretch}{1.24}
\begin{tabularx}{\textwidth}{@{}X r r r r r r@{}}
\toprule
 & \multicolumn{3}{c}{\textbf{APIs.guru (367 sampled)}} & \multicolumn{3}{c}{\textbf{GitHub (90 stratified)}} \\
\cmidrule(lr){2-4}\cmidrule(lr){5-7}
\textbf{Tool} & \textbf{Resolved} & \textbf{Checks} & \textbf{Disagree} & \textbf{Resolved} & \textbf{Checks$^{*}$} & \textbf{Disagree} \\
\midrule
\texttt{@redocly/openapi-core 2.62.1} & 367 & 25,358 & \cellcolor{okbg}\textcolor{okfg}{0} & 88 & 3,933 & \cellcolor{okbg}\textcolor{okfg}{0} \\
\texttt{@readme/openapi-parser 9.1.0} & 367 & 25,358 & \cellcolor{okbg}\textcolor{okfg}{0} & \cellcolor{t1low}81 & 3,142 & \cellcolor{okbg}\textcolor{okfg}{0} \\
\texttt{@apidevtools/swagger-parser 13.1.0} & 367 & 25,358 & \cellcolor{okbg}\textcolor{okfg}{0} & \cellcolor{t1low}78 & 2,940 & \cellcolor{okbg}\textcolor{okfg}{0} \\
\texttt{prance 26.7.19.0} & \cellcolor{t1mid}264 & 15,005 & \cellcolor{okbg}\textcolor{okfg}{0} & \cellcolor{t1mid}55 & 1,876 & \cellcolor{okbg}\textcolor{okfg}{0} \\
\texttt{openapi-generator 7.26.0} (\texttt{-g openapi}) & 367 & 25,044$^{*}$ & \cellcolor{t1abort}\textcolor{aborttxt}{\textbf{35 (7)}} & 89 & 3,614 & \cellcolor{t1abort}\textcolor{aborttxt}{\textbf{133 (17)}} \\
\bottomrule
\end{tabularx}
\par\vspace{3pt}
\begin{minipage}{\textwidth}\scriptsize\raggedright\color{codecomment}
Cell shading: \swatch{okbg}\,zero disagreements \quad \swatch{t1low}\,/\,\swatch{t1mid}\,reduced resolution coverage \quad \swatch{t1abort}\,silent semantic disagreements (description count in parentheses).\\
$^{*}$On APIs.guru, 314 of 25,358 examples did not map to a comparable pointer in \texttt{openapi-generator}'s re-exported documents. On GitHub, unevaluated example counts (primarily leftover external references or missing pointers in single-file outputs) were 442 for \texttt{openapi-generator}, 320 each for \texttt{@apidevtools/swagger-parser} and \texttt{@readme/openapi-parser} (concentrated in 7 descriptions where circular external references remained uninlined under \texttt{dereference.circular: "ignore"}), 29 for \texttt{@redocly/\allowbreak{}openapi-\allowbreak{}core}, and 0 for \texttt{prance}.
\end{minipage}
\end{table}

Zero disagreements across four tools comes with two caveats. The first is coverage, because aborting on hard descriptions shrinks the verdict denominator. On APIs.guru, \texttt{prance} failed to resolve 103 of 367 descriptions (28.1\%), consisting of 33 rejected by its validation step, 29 YAML duplicate-mapping-key errors (all in \texttt{amazonaws.com}), 29 hitting its default recursion limit of 1, 9 failing on percent-encoded \texttt{\{} and \texttt{\}} in JSON Pointer fragments, and 3 others. On the harder GitHub sample, with its 50 multi-file closures, \texttt{prance} resolved 55 of 90 (hitting its recursion limit on 16), \texttt{swagger-\allowbreak{}parser} resolved 78, and \texttt{@readme/\allowbreak{}openapi-\allowbreak{}parser} resolved 81. Not every load failure is a tool defect. The two GitHub descriptions that \texttt{@redocly/\allowbreak{}openapi-\allowbreak{}core} could not load trigger a JavaScript YAML \texttt{"deficient indentation"} parse error (also rejected by \texttt{swagger-\allowbreak{}parser} and \texttt{@readme/\allowbreak{}openapi-\allowbreak{}parser}, though accepted by PyYAML, and YAML 1.2.2 conformance on those two files was not adjudicated), and the remaining failures mix malformed pointers, \texttt{\$ref}s inside \texttt{x-} extensions omitted from the closure (\texttt{Normation/\allowbreak{}rudder}, \texttt{ahx/\allowbreak{}openapi\_\allowbreak{}first}), and \texttt{\$id} resolution errors. The single GitHub description that \texttt{openapi-\allowbreak{}generator} failed to resolve (\texttt{hey-\allowbreak{}api/\allowbreak{}hey-\allowbreak{}api}) aborted in \texttt{ReferenceVisitor} on a component schema name containing a backtick and square brackets. Still, zero disagreements on 1,876 examples is a weaker statement than zero on 3,933.

The second caveat is sensitivity. An example-based differential can only see a defect that some example happens to exercise. \texttt{\$id} appears in 1.4\% of GitHub 3.1 descriptions and \texttt{\$ref} siblings in 6.9\% (0.0\% and 7.5\% on APIs.guru 3.1), so the chance that one of those also carries an example at the right pointer is small. Defects in these areas exist all the same. A community-filed issue shows \texttt{@redocly/\allowbreak{}openapi-\allowbreak{}core} resolving fragment references inside an \texttt{\$id} scope against the document root (Redocly/redocly-cli issue~\texttt{\#1233}), and the reference validator itself applied 3.0 \texttt{\$ref} siblings (Section~\ref{sec:4.4}). Section~\ref{sec:6} addresses both. The corpus differential measures what goes wrong on real documents at scale, and it does not certify a tool.

The fifth tool is different. \texttt{openapi-\allowbreak{}generator} exited without error on all 367 APIs.guru descriptions and resolved 89 of 90 on GitHub, yet its resolved view disagreed with the reference on 24 descriptions. On GitHub, disagreements reached 17 of 89 resolved descriptions (19.1\%) and 133 of 3,614 examples (3.7\%), split into 72 invalid examples wrongly accepted and 61 valid examples wrongly rejected. On APIs.guru, disagreements were rarer and heavily one-sided, with 35 instances across 7 descriptions (29 invalid examples wrongly accepted and 6 valid examples wrongly rejected). The tool reported no error on any of the 24. Its output simply meant something else.

\rqanswer{RQ3}{Four of five resolvers never disagreed on any description they could resolve (subject to coverage and sensitivity bounds), whereas \texttt{openapi-\allowbreak{}generator 7.26.0} produced 168 silent disagreements across 24 sampled descriptions while exiting cleanly on all 24.}

\subsection{RQ4: What the generator changed}\label{sec:5.4}

Single-change counterfactual attribution (Section~\ref{sec:4.5}) was run on the 133 GitHub disagreements (the 35 APIs.guru disagreements were not passed through the undo harness; their structural \texttt{type: object} and \texttt{nullable} causes are examined below). It causally verifies 131 of the 133 (98.5\%), because undoing one rewrite class in isolation restores agreement with the reference for each (Table~\ref{tab:6}). The two remaining instances (one in \texttt{formbricks/\allowbreak{}formbricks}, one in \texttt{jsdelivr/\allowbreak{}data.jsdelivr.com}) did not return to agreement under any single undo nor under all five combined, because the generator's output contains unresolved references.

\begin{table}[tbp]
\centering
\caption{\textbf{Counterfactual attribution of GitHub disagreements.} Five single-class output rewrites causally explain 131 of 133 (98.5\%) \texttt{openapi-generator 7.26.0} GitHub disagreements, led by the top two 3.1-to-3.0 rewrites (86.5\%).}
\label{tab:6}
\scriptsize
\setlength{\tabcolsep}{3.5pt}
\renewcommand{\arraystretch}{1.26}
\begin{tabularx}{\textwidth}{@{}r >{\raggedright\arraybackslash}X r r@{\hspace{9pt}}>{\raggedright\arraybackslash}p{3.45cm} >{\raggedright\arraybackslash}p{3.05cm}@{}}
\toprule
\textbf{\#} & \textbf{Output rewrite} & \textbf{Disagree} & \textbf{FA / FR} & \textbf{Descriptions$^{*}$} & \textbf{Status (21 Dec 2026)} \\
\midrule
1 & \texttt{type: object} dropped from 3.1 object schemas & \cellcolor{t1high}\textbf{79 (59.4\%)} & 72 / 7 & 7 & \badge{stdeferbg}{stdeferfg}{Open} \textcolor{mutedtxt}{(3.1 norm./ser.)} \\
2 & \texttt{"null"} in a type array (or \texttt{oneOf}) rewritten to \texttt{nullable: true} under 3.1 & \cellcolor{t1mid}\textbf{36 (27.1\%)} & 0 / 36 & 7 & \badge{stdeferbg}{stdeferfg}{Open} \textcolor{mutedtxt}{(3.1 norm.)} \\
3 & Typeless 3.0 schema in a \emph{referenced file} given \texttt{type: object} & \cellcolor{t1low}8 (6.0\%) & 0 / 8 & 1 (\texttt{sailpoint-\allowbreak{}oss/\allowbreak{}api-\allowbreak{}specs}) & \badge{streviewbg}{streviewfg}{PR~\#25414} \textcolor{mutedtxt}{(under review)} \\
4 & 3.1 numeric \texttt{exclusive\-Minimum}/\allowbreak{}\texttt{Maximum} rewritten as 3.0 booleans & \cellcolor{t1low}6 (4.5\%) & 0 / 6 & 2 (\texttt{scalar/\allowbreak{}scalar}, \texttt{fuma-\allowbreak{}nama/\allowbreak{}fumadocs}; 1 shared demo spec) & \badge{stdeferbg}{stdeferfg}{Open} \textcolor{mutedtxt}{(3.1 norm.)} \\
5 & \texttt{oneOf} whose branches list only \texttt{required} emptied to \mbox{\texttt{oneOf: []}} & \cellcolor{t1low}2 (1.5\%) & 0 / 2 & 1 (\texttt{opensandbox-\allowbreak{}group/\allowbreak{}OpenSandbox}) & \badge{stdeferbg}{stdeferfg}{Open} \\
\midrule
\rowcolor{sumrow} & \textbf{Attributed subtotal} & \textbf{131 (98.5\%)} & \textbf{72 / 59} & \textbf{17} & \\
 & Unattributed (unresolved \texttt{\$ref} in output) & 2 (1.5\%) & 0 / 2 & 2$^{\dagger}$ & \textcolor{mutedtxt}{not in 5 undo classes} \\
\rowcolor{sumrow} & \textbf{Total} & \textbf{133 (100.0\%)} & \textbf{72 / 61} & \textbf{17 (distinct)} & \\
\bottomrule
\end{tabularx}
\par\vspace{3pt}
\begin{minipage}{\textwidth}\scriptsize\raggedright\color{codecomment}
FA = false acceptance (invalid example accepted); FR = false rejection (valid example rejected).\\
$^{*}$Counts across Classes 1--5 sum to 18 because \texttt{stacks-network/stacks-core} triggers both Class 1 and Class 2.\\
$^{\dagger}$One instance each in \texttt{formbricks/formbricks} and \texttt{jsdelivr/data.jsdelivr.com}; both descriptions are already counted in Class 2, so the distinct total remains 17.
\end{minipage}
\end{table}

The top two classes are two sides of one 3.1-to-3.0 down-conversion pipeline, together accounting for 115 of 133 GitHub disagreements (86.5\%). \texttt{openapi-\allowbreak{}generator}'s 3.1 normalizer (\texttt{NORMALIZE\_\allowbreak{}31SPEC}) translates 3.1 schemas into 3.0 fields on the underlying \texttt{swagger-\allowbreak{}parser} model, and the \texttt{openapi} generator then serializes that model back under \texttt{openapi: 3.1.0}. This also explains why disagreements are far denser on GitHub than on APIs.guru, since 80 of the 90 sampled GitHub descriptions are OpenAPI 3.1. Because these rewrites sit inside the shared \texttt{NORMALIZE\_\allowbreak{}31SPEC} and \texttt{swagger-\allowbreak{}parser} pipeline and overlap long-running upstream 3.1 issues, no standalone pull request was filed for Classes 1 and 2 in this study. The generator's own Python templates consume that 3.0-shaped internal model directly (passing \texttt{oas-\allowbreak{}bench} cases \texttt{gen-\allowbreak{}001} and \texttt{gen-\allowbreak{}004} for nullable type arrays and numeric exclusive bounds), so Classes 1, 2, and 4 corrupt the re-exported \texttt{-g openapi} contract seen by downstream OpenAPI 3.1 consumers rather than every generated client; by contrast, Class 3 (below) and the defects in Section~\ref{sec:5.5} propagate directly into generated Python code.

In Class 1 (79 GitHub disagreements), that round-trip strips \texttt{type: object} from 3.1 object schemas. On APIs.guru, the structural damage is visible without examples. Across all seven sampled 3.1 providers with object component schemas (100 descriptions), 6,059 of 6,079 object component schemas (99.7\%) lose \texttt{type: object}. In JSON Schema, \texttt{properties} constrains only object instances and ignores other types, so an untyped schema still passes every valid object while silently accepting scalars and arrays such as \texttt{"abc"} and \texttt{[7]}. Because a dropped constraint can only be exposed by an instance the original schema rejected, those 6,059 rewritten APIs.guru schemas surface as at most 29 false acceptances (confirming Section~\ref{sec:5.3}'s sensitivity caveat). On GitHub, Class 1 accounts for all 72 false acceptances and also causes 7 false rejections inside \texttt{oneOf} unions, because a valid non-object value (such as a scalar or an array of strings) then matches both its own branch and the untyped object branch.

In Class 2 (36 GitHub disagreements), the same normalizer replaces \texttt{"null"} inside a 3.1 type array or \texttt{oneOf} with the 3.0 keyword \texttt{nullable: true}. Because 3.1 validators ignore \texttt{nullable: true}, every affected schema silently rejects \texttt{null}. On APIs.guru, \texttt{vercel.com} version 0.0.1 declares \texttt{type: [string, "null"]} yet rejects its own \texttt{null} example after the rewrite. Together, Classes 2 through 5 and the two unattributed instances account for the remaining 54 GitHub false rejections.

Class 3 is subtler and specific to multi-file descriptions. In OpenAPI 3.0 a schema without \texttt{type} admits any value. When such a schema sits in the root file, the generator keeps it typeless. When the same schema is reached through a whole-file \texttt{\$ref} (targeting an entire external schema file), or sits in an external file reached through a non-schema reference (a path item, response, parameter, or request body), the external file is deserialized by a different code path that instantiates a generic object schema whose constructor sets \texttt{type: object}. In a standalone Python client reproduction on \texttt{sailpoint-\allowbreak{}oss/\allowbreak{}api-\allowbreak{}specs} (PR~\texttt{\#25414}), the generated model rejects strings, numbers, booleans, and arrays. No single-file corpus can find this.

\rqanswer{RQ4}{Five output rewrites causally explain 131 of 133 GitHub disagreements (98.5\%). Down-conversion from 3.1 to 3.0 under an \texttt{openapi: 3.1.0} header drives 86.5\% of them, while multi-file deserialization asymmetry causes an additional class invisible to single-file corpora.}

\subsection{RQ5: Generated Python clients}\label{sec:5.5}

Generated Python clients usually load their own examples, yet 11.3\% of eligible APIs.guru descriptions fail even to generate or import, and most runtime load failures trace to a single generator bug. In total, 62 of the 367 sampled APIs.guru descriptions qualified. Seven (11.3\%) produced a Python client that failed to generate or import due to \texttt{NameError}, \texttt{ModuleNotFoundError}, or an unevaluable Pydantic type annotation (\texttt{biapi.pro}, three \texttt{codat.io} descriptions, \texttt{cpy.re/\allowbreak{}peertube}, \texttt{rebilly.com}, \texttt{twitter.com}). Across the 55 clients that imported, 18 component examples were skipped because \texttt{openapi-\allowbreak{}generator} emitted no Python class for their schema, leaving 681 examples tried. Of those, 19 (2.8\%) failed to load across 6 descriptions. Thirteen of those 19 are generator defects, with 11 coming from a single regular-expression bug in \texttt{twinehealth.com} (Section~\ref{sec:6.3}) and 2 from undefined class names. The other 6 are authoring errors or specification gray areas.

On the 90-description GitHub sample, only 5 descriptions qualified because most active GitHub descriptions attach examples to operation media types rather than root \texttt{/\allowbreak{}components/\allowbreak{}schemas/\allowbreak{}<Name>} definitions. Three generated and loaded all 8 instances cleanly (\texttt{OpenLightingProject/\allowbreak{}open-\allowbreak{}fixture-\allowbreak{}library}, \texttt{evcc-\allowbreak{}io/\allowbreak{}evcc}, \texttt{langflow-\allowbreak{}ai/\allowbreak{}langflow}). The other two failed generation. \texttt{hatchet-\allowbreak{}dev/\allowbreak{}hatchet} aborted with \texttt{"Codegen Property not yet supported in getPydanticType"}, and \texttt{mcowger/\allowbreak{}plexus} referenced a file whose path contains unencoded \texttt{\{} and \texttt{\}} characters (invalid in a URI reference, so not counted against the tool).

\rqanswer{RQ5}{Seven of 62 eligible APIs.guru clients failed to generate or import, and 19 of 681 component examples failed to load in clients that did (11 from one leading-slash regex defect patched in Section~\ref{sec:6.3}).}

\subsection{RQ6: Breaking-change agreement}\label{sec:5.6}

On the 92 consecutive APIs.guru version pairs that both detectors could load, \texttt{oasdiff 1.33.0} and \texttt{openapi-\allowbreak{}changes 0.2.12} disagreed on 31 (33.7\%), and every disagreement pointed the same way, with \texttt{openapi-\allowbreak{}changes} flagging breaking and \texttt{oasdiff} not (Table~\ref{tab:7}). Nearly three quarters (23 of 31) stem solely from removed or changed \texttt{servers} URLs, and the other 8 from removing component schemas or properties that no operation references (\texttt{oasdiff} warns on three of those eight). Neither tool is wrong, because the specification gives no guidance on operational metadata or unreferenced components. Even so, a team switching diff tools in CI sees its breaking-change rate on identical API history swing by 33.7 percentage points (\texttt{openapi-\allowbreak{}changes} flags 91 of 92 pairs versus 60 for \texttt{oasdiff}), a property of tool policy rather than of the API.

Those 92 readable pairs are three quarters of the 123 formed in Section~\ref{sec:4.7}. The remaining 31 (25.2\%) could not be compared because at least one tool failed to load them. Twenty-eight (all \texttt{adyen.com} pairs) failed in both tools under a shared Go YAML scanner lineage (\texttt{oasdiff/\allowbreak{}yaml3} under \texttt{oasdiff} and \texttt{pb33f/\allowbreak{}go-\allowbreak{}yaml} under \texttt{openapi-\allowbreak{}changes}, Section~\ref{sec:6.2}), while 3 \texttt{googleapis.com} pairs (\texttt{cloudbuild}, \texttt{dialogflow}, and \texttt{iam}) failed in \texttt{oasdiff} alone on duplicate templated paths. The 28 YAML failures are the clearest instance in this study of one defect hiding the measurement of another.

\begin{table}[tbp]
\centering
\caption{\textbf{Breaking-change detector agreement.} On 92 readable APIs.guru version pairs, \texttt{oasdiff 1.33.0} and \texttt{openapi-changes 0.2.12} disagree on 33.7\% (all one-sided policy differences), while 31 further pairs fail to load in at least one tool (123 pairs across 56 APIs).}
\label{tab:7}
\footnotesize
\setlength{\tabcolsep}{5pt}
\renewcommand{\arraystretch}{1.22}
\begin{tabularx}{\textwidth}{@{}X r r r@{}}
\toprule
\textbf{Outcome} & \textbf{Pairs} & \textbf{Share of 123} & \textbf{Share of 92 readable} \\
\midrule
Both report at least one breaking change & 60 & 48.8\% & 65.2\% \\
Both report no breaking change & 1 & 0.8\% & 1.1\% \\
\rowcolor{t1mid} \textbf{\texttt{openapi-\allowbreak{}changes} breaking, \texttt{oasdiff} not} & \textbf{31} & \textbf{25.2\%} & \textbf{33.7\%} \\
\quad \textcolor{mutedtxt}{of which: solely a removed or changed server URL} & 23 & & 25.0\% \\
\quad \textcolor{mutedtxt}{of which: removal of unreferenced component schemas/properties} & 8 & & 8.7\% \\
\texttt{oasdiff} breaking, \texttt{openapi-\allowbreak{}changes} not & \textcolor{zerotxt}{0} & \textcolor{zerotxt}{0.0\%} & \textcolor{zerotxt}{0.0\%} \\
\midrule
\rowcolor{t1abort} \textbf{Excluded: both tools error (Go YAML scanner, tab after indentation)} & \textcolor{aborttxt}{\textbf{28}} & \textcolor{aborttxt}{\textbf{22.8\%}} & \textcolor{zerotxt}{n/a} \\
\rowcolor{sumrow} Excluded: \texttt{oasdiff} error (duplicate templated path), \texttt{openapi-\allowbreak{}changes} breaking & 3 & 2.4\% & \textcolor{zerotxt}{n/a} \\
\bottomrule
\end{tabularx}
\end{table}

The whole-pair verdict also hides how much each tool sees. With one tool flagging 98.9\% of readable pairs, two tools can agree that a release is breaking while one of them drops hundreds of individual breaking edits, as long as a single edit survives. (Because the cycle defect below only suppresses changes rather than inventing them, repairing it can move verdicts only toward ``breaking'', where \texttt{openapi-\allowbreak{}changes} already flags 91 of 92.) Section~\ref{sec:6.1} shows that gap on one public Stripe version pair, where the engine under \texttt{openapi-\allowbreak{}changes} reported 87 breaking changes before a cycle fix and 407 after.

\rqanswer{RQ6}{On 92 readable version pairs, the two detectors disagreed on 31 (33.7\%), strictly over operational policy (23 solely on \texttt{servers}), while a shared YAML scanner defect blocked 28 further pairs from comparison.}

\section{Upstream remediation and validation}\label{sec:6}

Every defect that reached a maintainer went with a minimal reproducing description and, where applicable, the specification text it violates. For most defects, the report also included a measured effect on a public description (Table~\ref{tab:8}). Table~\ref{tab:8} lists the nine pull requests across six repositories along with the instrument or review step that surfaced each defect. The first issues were filed on 18 October 2026, pull requests were opened between 22 October and 4 November, and merges ran through 9 November (all tracker dates in UTC). Status follows the project trackers as of 21 December 2026.

\begin{table}[tbp]
\centering
\caption{\textbf{Upstream pull requests.} Nine pull requests resulting from corpus sweeps, targeted \texttt{oas-bench} probes, and review (six merged or integrated; three under review as of 21 December 2026, UTC).}
\label{tab:8}
\scriptsize
\setlength{\tabcolsep}{3.5pt}
\renewcommand{\arraystretch}{1.28}
\begin{tabularx}{\textwidth}{@{}>{\raggedright\arraybackslash}p{1.45cm} >{\raggedright\arraybackslash}p{2.65cm} >{\raggedright\arraybackslash}p{1.50cm} >{\raggedright\arraybackslash}p{3.15cm} >{\raggedright\arraybackslash}X >{\raggedright\arraybackslash}p{2.65cm}@{}}
\toprule
\textbf{Found by} & \textbf{Project (ecosystem)} & \textbf{Issue / PR} & \textbf{Defect} & \textbf{Measured effect} & \textbf{Status} \\
\midrule
Minimal probe & \texttt{pb33f/\allowbreak{}libopenapi} (Go; \texttt{openapi-\allowbreak{}changes}, \texttt{vacuum}, \texttt{wiretap}, \texttt{doctor}) & \href{https://github.com/pb33f/libopenapi/issues/662}{\#662} /\newline \href{https://github.com/pb33f/libopenapi/pull/667}{PR~\#667} & One circular reference anywhere marked every schema circular; changes vanished & Stripe \texttt{spec3.json}: 87 $\rightarrow$ 407 breaking; maintainer 300-edit check: 0 $\rightarrow$ 300 & \badge{stmergedbg}{stmergedfg}{Merged}\newline 24 Oct; \texttt{v0.41.7} \\
\arrayrulecolor{hairline}\hline\arrayrulecolor{black}
Maintainer review & \texttt{pb33f/\allowbreak{}libopenapi} & \href{https://github.com/pb33f/libopenapi/pull/670}{PR~\#670} & Quick-hash mode built every referenced schema before checking hash cache & \texttt{docusignv3.1.\allowbreak{}json} self-diff: 203\,ms / 342\,MB $\rightarrow$ 99\,ms / 155\,MB & \badge{stmergedbg}{stmergedfg}{Merged}\newline 27 Oct; \texttt{v0.41.8} \\
\arrayrulecolor{hairline}\hline\arrayrulecolor{black}
Minimal probe & \texttt{pb33f/\allowbreak{}libopenapi} & \href{https://github.com/pb33f/libopenapi/issues/663}{\#663} /\newline \href{https://github.com/pb33f/libopenapi/pull/668}{PR~\#668} & Replaced, inlined, or retargeted \texttt{\$ref} stopped comparison before diffing target & +117 breaking changes on same Stripe pair (PR branch before rollup) & \badge{stmergedbg}{stmergedfg}{Integrated}\newline 1 Nov (\href{https://github.com/pb33f/libopenapi/pull/686}{\#686}); \texttt{v0.42.0}, \texttt{openapi-\allowbreak{}changes v0.4.1}, \texttt{vacuum v0.36.2} \\
\arrayrulecolor{hairline}\hline\arrayrulecolor{black}
RQ6 & \texttt{oasdiff/\allowbreak{}yaml3} (Go; \texttt{oasdiff}, \texttt{kin-\allowbreak{}openapi}, \texttt{oapi-\allowbreak{}codegen}) & \href{https://github.com/oasdiff/oasdiff/issues/1356}{\texttt{oasdiff}\allowbreak{}\#1356} /\newline \href{https://github.com/oasdiff/yaml3/pull/18}{PR~\#18} & Scanner rejected tab after block-scalar indentation (YAML 1.2.2 Ex.\ 8.2) & 31 APIs.guru files newly load, 1 parses further, 1,929 byte-identical, 0 regressions & \badge{stmergedbg}{stmergedfg}{Merged}\newline 26 Oct; \texttt{yaml3 v0.0.15/16}, \texttt{yaml v0.1.3}; \texttt{oapi-\allowbreak{}codegen v2.9.0}$^{*}$ \\
\arrayrulecolor{hairline}\hline\arrayrulecolor{black}
RQ5 & \texttt{OpenAPITools/\allowbreak{}openapi-\allowbreak{}generator} (Java; Python) & \href{https://github.com/OpenAPITools/openapi-generator/issues/25411}{\#25411} /\newline \href{https://github.com/OpenAPITools/openapi-generator/pull/25413}{PR~\#25413} & \texttt{pattern} starting with \texttt{/} parsed as \texttt{/literal/flags} regex, truncated or aborted & \texttt{twinehealth.\allowbreak{}com}: 11/11 previously rejected valid examples load & \badge{stmergedbg}{stmergedfg}{Merged}\newline 29 Oct; \texttt{v7.27.0} \\
\arrayrulecolor{hairline}\hline\arrayrulecolor{black}
Reference validator & \texttt{python-\allowbreak{}openapi/\allowbreak{}openapi-\allowbreak{}schema-\allowbreak{}validator} (Python) & \href{https://github.com/python-openapi/openapi-schema-validator/issues/304}{\#304} /\newline \href{https://github.com/python-openapi/openapi-schema-validator/pull/305}{PR~\#305} & 3.0 validator applied \texttt{\$ref} sibling keywords & 3.0 payloads no longer wrongly rejected nor \texttt{required} skipped; 3.1/3.2 unchanged & \badge{stmergedbg}{stmergedfg}{Merged}\newline 9 Nov (\texttt{main}; release pending) \\
\arrayrulecolor{hairline}\hline\arrayrulecolor{black}
RQ4 & \texttt{OpenAPITools/\allowbreak{}openapi-\allowbreak{}generator} & \href{https://github.com/OpenAPITools/openapi-generator/issues/25412}{\#25412} /\newline \href{https://github.com/OpenAPITools/openapi-generator/pull/25414}{PR~\#25414} & Typeless 3.0 schema in referenced file coerced to \texttt{type: object} & \texttt{sailpoint-\allowbreak{}oss/\allowbreak{}api-\allowbreak{}specs}: 8 disagreements; model accepts primitives & \badge{streviewbg}{streviewfg}{Under review}\newline CI green \\
\arrayrulecolor{hairline}\hline\arrayrulecolor{black}
Minimal probe / \#1233 & \texttt{Redocly/\allowbreak{}redocly-\allowbreak{}cli} (TS; \texttt{@redocly/\allowbreak{}openapi-\allowbreak{}core}) & \href{https://github.com/Redocly/redocly-cli/issues/1233}{\#1233} /\newline \href{https://github.com/Redocly/redocly-cli/pull/3305}{PR~\#3305} & \texttt{\$ref} resolved against file URI, ignoring enclosing \texttt{\$id} & Fragment and relative refs inside \texttt{\$id} resolve without unused-component regression & \badge{streviewbg}{streviewfg}{Under review}\newline rebased 16 Dec \\
\arrayrulecolor{hairline}\hline\arrayrulecolor{black}
RQ1 / \#1360 & \texttt{tfranzel/\allowbreak{}drf-\allowbreak{}spectacular} (Python; DRF) & \href{https://github.com/tfranzel/drf-spectacular/issues/1360}{\#1360} /\newline \href{https://github.com/tfranzel/drf-spectacular/pull/1555}{PR~\#1555} & Pagination and type-hint schemas emit \texttt{nullable: true} under 3.1 & \texttt{PokeAPI/\allowbreak{}pokeapi}: 100/100 \texttt{nullable} leaks removed & \badge{streviewbg}{streviewfg}{Under review}\newline opened 4 Nov \\
\bottomrule
\end{tabularx}
\par\vspace{3pt}
\begin{minipage}{\textwidth}\scriptsize\raggedright\color{codecomment}
$^{*}$Also merged onto \texttt{getkin/kin-openapi} \texttt{master} via \href{https://github.com/getkin/kin-openapi/pull/1387}{PR~\#1387} on 28 Oct 2026 prior to its 7 Nov migration to \texttt{go.yaml.in/yaml/v4} in \texttt{v0.153.0} (Section~\ref{sec:6.2}).
\end{minipage}
\end{table}

Three of these deserve a narrative.

\subsection{One cycle poisons the document (\texttt{libopenapi})}\label{sec:6.1}

\texttt{openapi-\allowbreak{}changes} is a breaking-change reporter whose comparison engine is \texttt{pb33f/\allowbreak{}libopenapi}, the library that also powers the \texttt{vacuum} linter. While constructing minimal \texttt{oas-\allowbreak{}bench} probes for \texttt{\$ref} edits, I encountered two stacked defects that hide breaking changes whenever a document contains a cycle or replaces a \texttt{\$ref}.

The minimal reproduction (Listing~\ref{lst:2}, public in issue~\texttt{\#662}) has four schemas, where \texttt{Owner} references \texttt{Pet} and \texttt{A} and \texttt{B} reference each other. \texttt{Pet} is not on any loop. Inlining \texttt{Owner.pet} and adding \texttt{required: [name]} produces no report at all. Deleting the unrelated \texttt{A}/\texttt{B} cycle makes \texttt{openapi-\allowbreak{}changes} report one non-breaking \texttt{\$ref} change, whereas writing the same edit inline-to-inline reports a breaking change.

\begin{lstlisting}[style=codeblock,caption={An unrelated cycle (\texttt{A} $\leftrightarrow$ \texttt{B}) hides an edit to \texttt{Owner.pet}.},label={lst:2}]
openapi: 3.0.3
info: { title: cycle-repro, version: '1' }
paths: {}
components:
  schemas:
    Owner: { type: object, properties: { pet: { $ref: '#/components/schemas/Pet' } } }
    Pet:   { type: object, properties: { name: { type: string } } }
    A:     { type: object, properties: { b: { $ref: '#/components/schemas/B' } } }
    B:     { type: object, properties: { a: { $ref: '#/components/schemas/A' } } }
# new version: Owner.pet inlined as Pet's content plus required: [name]
\end{lstlisting}

The first defect lived in the cycle detector. The function that asks ``is this schema on a reference loop?'' kept one shared duplicate-tracking map across every circular-reference result in the document. Every recorded loop journey (the traversal path that reaches and closes a cycle) repeats its loop point, so once the document contained a single cycle the function answered yes for every schema. Two things followed. The comparison's \texttt{\$ref} branches, on seeing ``circular'', discarded the change they had just recorded. And in quick-hash mode (which hashes referenced schemas to skip re-comparing identical targets, and which \texttt{openapi-\allowbreak{}changes} enables by default), every inline schema hashed to zero, so edits inside inline schemas were skipped too. An inline \texttt{name} changing from \texttt{string} to \texttt{integer} went unreported if the document also contained \mbox{\texttt{A -> B -> A}}. Since recursive schemas are routine across both corpora (Section~\ref{sec:5.1}), this was not an edge case.

The fix (PR~\texttt{\#667}) makes the check specific so that a schema is circular only if the node its reference resolves to lies on the loop portion of some recorded journey. Matching by resolved node rather than by \texttt{\$ref} string is necessary because a relative cross-file reference such as \texttt{b.yaml\#/\allowbreak{}B} never equals the journey's absolute definitions, and comparing strings would hang on cross-file cycles. Inline schemas are not references and are never circular. The maintainer reproduced the defect independently with 300 \texttt{type: string} to \texttt{type: integer} edits on his Stripe fixture (0 reported before, 300 after), merged within three days, and wrote in the release notes that ``a single circular reference made libopenapi treat every schema in the document as circular. Changes just vanished.''

The second defect was hiding under the first. Even with cycles fixed, replacing a \texttt{\$ref} with an inline schema (or vice versa) or retargeting a \texttt{\$ref} to another schema still produced only a non-breaking ``\texttt{\$ref} changed'' entry, and the target schema behind the new reference was never compared. Git history showed a June 2025 regression in which one commit had added target-schema comparison and a commit the next day restored the early return with tests asserting exactly one change. An early stress test on Stripe with 500 \texttt{\$ref} swaps had reported zero changes before either fix. Half the swaps were identical copies (Stripe already requires most properties), the cycle defect dropped the rest, and isolating a swap from the cycle exposed only the early return. Neither defect was visible until the other was removed.

PR~\texttt{\#668} keeps the \texttt{\$ref} change and then compares the target schemas like any other pair, stopping only when a side does not resolve, lies on a cycle (or loop checking was skipped), or is a 3.1 \texttt{\$ref} with sibling keywords (whose internal \texttt{allOf} form does not align field by field). Three equivalence helpers (nullable wraps, simple \texttt{allOf} object views, and type arrays against scalar \texttt{anyOf}) also look through references so an edit behind a \texttt{\$ref} produces the same report as the identical inline edit. Across five real Stripe version pairs from 2025-03 to 2026-09 (separate from the multi-year 2024-01 to 2026-09 span in Table~\ref{tab:9}) with both patches applied, the engine lost no prior change and added 284 changes. Hand-checking all 24 newly reported breaking changes confirmed every one was genuine (for example, \texttt{alma\_\allowbreak{}installments.count} no longer required, and a terminal-reader response widening to an \texttt{anyOf} of two schemas).

During review, comparing shared schemas inside unions also exposed two engine edge cases, where a naive per-pair memo would corrupt \texttt{oneOf}/\texttt{anyOf} candidate scoring and the breaking-change summary double-counted \texttt{allOf} changes. Both were resolved alongside PR~\texttt{\#668} in rollup PR~\texttt{\#686} (using a per-comparison context and single-counting \texttt{allOf}), shipping in \texttt{libopenapi v0.42.0}, \texttt{openapi-\allowbreak{}changes v0.4.1}, and \texttt{vacuum v0.36.2}.

PR~\texttt{\#670} answers a performance concern raised during the \texttt{\#667} review. With cycles handled correctly, quick-hash mode had become slower than no quick hash on cyclic documents, because every non-circular reference built its target schema before looking the hash up (in the 300-edit Stripe comparison, 3,954 of 5,602 such builds, 70.6\%, found the hash already cached). Looking the key up first and building only on a miss halved the DocuSign self-diff (Table~\ref{tab:9}) with identical change sets. Quick-hash mode still trails quick-hash-off on the Stripe comparison (172 ms against 123 ms), because hashing referenced schemas is the work that mode exists to do.

\begin{table}[tbp]
\centering
\caption{\textbf{Measured \texttt{libopenapi} remediation impact.} Cycle and \texttt{\$ref} patches restore hundreds of silent breaking changes on Stripe, and cache-first lookup halves DocuSign self-diff time and allocated memory (medians of 8 interleaved \texttt{CompareDocuments} runs for timing and allocation rows).}
\label{tab:9}
\scriptsize
\setlength{\tabcolsep}{4.5pt}
\renewcommand{\arraystretch}{1.24}
\begin{tabularx}{\textwidth}{@{}>{\raggedright\arraybackslash}p{4.3cm} >{\raggedright\arraybackslash}p{2.55cm} >{\raggedright\arraybackslash}p{3.65cm} >{\raggedright\arraybackslash}X@{}}
\toprule
\textbf{Comparison} & \textbf{Before} & \textbf{After} & \textbf{Note} \\
\midrule
Stripe \texttt{spec3.json} 2025-11-12 to 2025-12-08, quick hash on & 79 changes, 7 breaking & \cellcolor{okbg}\textbf{1,169 changes, 14 breaking} (PR~\#667) & quick hash off on \texttt{main}: 1,168, 14 breaking$^{*}$ \\
Stripe \texttt{spec3.json} 2024-01-22 to 2026-09-29, quick hash on & 2,071 changes, 87 breaking & \cellcolor{okbg}\textbf{7,516 changes, 407 breaking} (PR~\#667) & quick hash off on \texttt{main}: 7,469, 407 breaking$^{*}$ \\
Same pair (quick-hash mode, default config), after PR~\#667 & Post-\#667 baseline & \cellcolor{okbg}\textbf{+117 breaking} (PR~\#668 branch) & Measured on PR branch before rollup \#686$^{\dagger}$ \\
Maintainer's \texttt{stripe.yaml} with 300 \texttt{string} to \texttt{integer} edits & 0 breaking & \cellcolor{okbg}\textbf{300 breaking} (PR~\#667) & \\
\midrule
\texttt{docusignv3.1.\allowbreak{}json} self-diff & 203\,ms, 342\,MB & \cellcolor{okbg}\textbf{99\,ms, 155\,MB} (PR~\#670) & 51.2\% less time, 54.7\% less allocated \\
\texttt{asana.yaml} self-diff & 27\,ms, 35\,MB & \cellcolor{okbg}19.5\,ms, 23\,MB (PR~\#670) & 27.8\% less time, 34.3\% less allocated \\
\texttt{stripe.yaml} 300-edit comparison & 195\,ms, 254\,MB & \cellcolor{okbg}172\,ms, 222\,MB (PR~\#670) & 11.8\% less time, 12.6\% less allocated (quick hash off: 123\,ms either way) \\
\bottomrule
\end{tabularx}
\par\vspace{3pt}
\begin{minipage}{\textwidth}\scriptsize\raggedright\color{codecomment}
$^{*}$The 1 and 47 extra total changes relative to quick-hash-off are non-breaking \texttt{\$ref} entries emitted by quick-hash mode itself; breaking-change counts match identically.\\
$^{\dagger}$Released totals in \texttt{libopenapi v0.42.0} may differ slightly because rollup PR~\#686 also fixed double-counting of \texttt{allOf} breaking changes.
\end{minipage}
\end{table}

\subsection{A tab after the indentation (\texttt{oasdiff/\allowbreak{}yaml3})}\label{sec:6.2}

Twenty-eight of the 123 version pairs in RQ6 failed in both tools because the Go YAML scanner rejected one or both files with ``found a tab character where an indentation space is expected'' (the other 3 excluded pairs were \texttt{googleapis.com} duplicate-endpoint rejections in \texttt{oasdiff} alone). The construct is a block scalar whose first content line is the indentation spaces followed by a tab (Listing~\ref{lst:3}).

\begin{lstlisting}[style=codeblock,caption={Valid YAML 1.2.2 block scalar (Example 8.2, test \texttt{R4YG}); \texttt{<TAB>} is \texttt{U+0009}.},label={lst:3}]
description: |-
  <TAB>Text that begins with a tab.
\end{lstlisting}

YAML 1.2.2~\cite{ref16} defines the content indentation of an auto-detected block scalar as the number of leading \emph{spaces} of its first non-empty line, so the tab is content and the value is \texttt{"\textbackslash{}tText that begins with a tab."}. This is the fourth item of specification Example 8.2 and test \texttt{R4YG} in the official YAML test suite~\cite{ref17}. PyYAML's pure-Python scanner and \texttt{ruamel.yaml} accept it, whereas \texttt{libyaml}, \texttt{gopkg.in/\allowbreak{}yaml.v3}, \texttt{go.yaml.in/\allowbreak{}yaml/\allowbreak{}v3}, \texttt{oasdiff/\allowbreak{}yaml3}, and \texttt{pb33f/\allowbreak{}go-\allowbreak{}yaml} all rejected it.

Across all 1,970 raw APIs.guru files (including the 10 files above 8 MB and the 7 excluded from the corpus as unparseable), \texttt{oasdiff 1.33.0} fails to load 80 files, consisting of 45 for non-YAML reasons (duplicate endpoints, unresolved external references, or malformed data) and 35 with YAML errors. Inspecting all 35 YAML failures shows that 32 hit this tab defect, 2 contain invalid U+009F control characters in \texttt{sendgrid.com} (not a tool defect), and 1 contains a U+2028 line separator in \texttt{bunq.com} (a YAML 1.1 versus 1.2 difference, set aside). By contrast, \texttt{prance}'s 29 YAML errors on APIs.guru (Section~\ref{sec:5.3}) are duplicate mapping keys in \texttt{amazonaws.com} rather than the tab construct, which its scanner accepts.

The upstream \texttt{yaml/\allowbreak{}go-\allowbreak{}yaml} project fixed the scanner on 19 October 2026 in its v4 line, but that fix could not reach \texttt{oasdiff} automatically because \texttt{oasdiff} read YAML through \texttt{oasdiff/\allowbreak{}yaml3} (a maintained v3 fork used by \texttt{oasdiff/\allowbreak{}yaml} and \texttt{getkin/\allowbreak{}kin-\allowbreak{}openapi}, and a companion v3 backport, \texttt{yaml/\allowbreak{}go-\allowbreak{}yaml} \texttt{\#453}, was closed because upstream v3 accepts security fixes only). I ported the one-condition change to \texttt{oasdiff/\allowbreak{}yaml3} so that before block indentation is detected, a tab is rejected only inside the parent's required indentation, and after detection the existing rule applies. (Top-level block scalars with content at column 0 remain out of scope because the fork clamps auto-detected indentation to at least one.) Validation passed \texttt{oasdiff}'s suite and lifted the 402-case YAML test suite from 307 to 311 with zero regressions. Loading all 1,970 APIs.guru files through \texttt{kin-\allowbreak{}openapi v0.149.0} left 1,929 with byte-identical re-serialized output, moved 1 (\texttt{codat.io} accounting) past YAML parsing to an unrelated specification error, and left 9 failing for unrelated reasons. Thirty-one production descriptions became newly loadable, covering Adyen's Checkout, Payment, and Payout services plus \texttt{amadeus.com}.

The \texttt{oasdiff} maintainer independently verified the patch on Adyen's Checkout description and merged it on 26 October 2026. It was tagged in \texttt{oasdiff/\allowbreak{}yaml3 v0.0.15} and \texttt{v0.0.16} and \texttt{oasdiff/\allowbreak{}yaml v0.1.3} on 26 October 2026, and merged onto \texttt{getkin/\allowbreak{}kin-\allowbreak{}openapi} \texttt{master} via PR~\texttt{\#1387} on 28 October 2026. Before tagging \texttt{kin-\allowbreak{}openapi v0.153.0} on 7 November 2026, \texttt{kin-\allowbreak{}openapi} completed its migration off both YAML forks to \texttt{go.yaml.in/\allowbreak{}yaml/\allowbreak{}v4 v4.0.0} (which carries the upstream v4 fix), while \texttt{oapi-\allowbreak{}codegen v2.9.0} carries \texttt{oasdiff/\allowbreak{}yaml v0.1.3} (direct) and \texttt{oasdiff/\allowbreak{}yaml3 v0.0.16} (indirect) in its \texttt{go.mod} dependency graph. Independently on the \texttt{pb33f} side, \texttt{pb33f/\allowbreak{}go-\allowbreak{}yaml} merged upstream \texttt{go-\allowbreak{}yaml v4.0.0} (including upstream tab-fix commit \texttt{85bfc376}) in \texttt{v0.2.0} on 18 November 2026; \texttt{pb33f/\allowbreak{}libopenapi} then pinned \texttt{v0.2.0}, and \texttt{pb33f/\allowbreak{}openapi-\allowbreak{}changes} upgraded from \texttt{v0.1.1} to \texttt{v0.2.0} in \texttt{v0.5.0} on 16 December 2026 (retained in \texttt{v0.6.0} on 21 December 2026). Table~\ref{tab:7} preserves the pinned 11 October 2026 baseline, and Section~\ref{sec:10} notes the follow-up re-score. After the fix, spot-checking previously unloadable pairs (Adyen Checkout 69 to 70 and Payment 67 to 68) confirmed that \texttt{oasdiff breaking} now returns diff reports instead of load errors.

\subsection{A pattern that starts with a slash (\texttt{openapi-\allowbreak{}generator})}\label{sec:6.3}

Eleven of the thirteen generator-caused client failures in RQ5 came from one description, \texttt{twinehealth.com}, and the pattern \texttt{/\allowbreak{}health\_\allowbreak{}question\_\allowbreak{}definition/\allowbreak{}[0-\allowbreak{}9]+}. The generated Python client rejected a value such as \texttt{"/health\_\allowbreak{}question\_\allowbreak{}definition/\allowbreak{}42"}, the example used in the public issue.

The Python generators post-process every \texttt{pattern} so that Perl-style \texttt{/\allowbreak{}pattern/\allowbreak{}flags} literals, which some authors write, become a bare pattern plus Python \texttt{re} flags. The check for ``already delimited'' was a leading-slash match (\texttt{matches("\textasciicircum{}/\allowbreak{}.*")}). Any ECMA-262 pattern beginning with a literal slash, which is to say any URL-path pattern, was therefore split at its last slash. As a result, \texttt{/\allowbreak{}health\_\allowbreak{}question\_\allowbreak{}definition/\allowbreak{}[0-\allowbreak{}9]+} became the truncated \texttt{health\_\allowbreak{}question\_\allowbreak{}definition} (anchored at the start by Python's \texttt{re.match}), \texttt{/\allowbreak{}ax\$|/\allowbreak{}bx\$} became \texttt{ax\$|} with \texttt{re.VERBOSE} attached from the \texttt{x} in the tail, and \texttt{/\allowbreak{}api/\allowbreak{}v1/\allowbreak{}users} picked up \texttt{re.UNICODE | re.DOTALL} from \texttt{u} and \texttt{s}. A single-slash pattern such as \texttt{/\allowbreak{}v1} threw an exception and aborted generation.

PR~\texttt{\#25413} recognizes a delimited pattern only when the whole string matches the \texttt{/\allowbreak{}.../\allowbreak{}flags} shape with properly escaped interior slashes, escapes interior slashes idempotently so the helper can be applied twice without harm, applies the same entry point across the three Python generator bases, and adds regression tests for each shape above. The generator's committed sample projects were unchanged by the fix. PR~\texttt{\#25413} was merged four days after filing and released in \texttt{7.27.0}. All 11 \texttt{twinehealth.com} examples load.

\subsection{Remaining patches and post-patch bench scores}\label{sec:6.4}

\begin{itemize}[leftmargin=1.6em,itemsep=2.5pt,topsep=3pt]

  \item \textbf{\texttt{openapi-\allowbreak{}schema-\allowbreak{}validator} (PR~\texttt{\#305}, merged, release pending).} The 3.0 validator now ignores keywords next to \texttt{\$ref}, and its \texttt{required}, \texttt{read\_\allowbreak{}required}, and \texttt{write\_\allowbreak{}required} checks ignore sibling keywords on property schemas that contain \texttt{\$ref}, so required properties are no longer silently skipped. The 3.1 and 3.2 validators continue evaluating siblings.

  \item \textbf{\texttt{Redocly/\allowbreak{}redocly-\allowbreak{}cli} (PR~\texttt{\#3305}, under review).} Tracks the active base URI separately from the physical file location and indexes embedded \texttt{\$id} schema resources during the existing typed walk (zero overhead for dialects without \texttt{\$id}). It resolves both \texttt{\#/\allowbreak{}\$defs/\allowbreak{}...} fragments and in-document \texttt{\$id} URI targets without rewriting locations, avoiding the unused-component lint regression seen in two earlier community attempts. The patch was reworked following maintainer review and rebased on 16 December 2026.

  \item \textbf{\texttt{drf-\allowbreak{}spectacular} (PR~\texttt{\#1555}, under review).} Routes hard-coded pagination response schemas and recursive type-hint resolution through the same 3.1 conversion already used for ordinary serializer fields. That single gap explains why \texttt{PokeAPI/\allowbreak{}pokeapi} emitted 100 \texttt{nullable: true} leaks on the \texttt{next} and \texttt{previous} fields of 50 paginated list schemas while emitting valid type arrays on its 61 other nullable fields.

\end{itemize}

\begin{figure}[tbp]
\centering
\includegraphics[width=\textwidth]{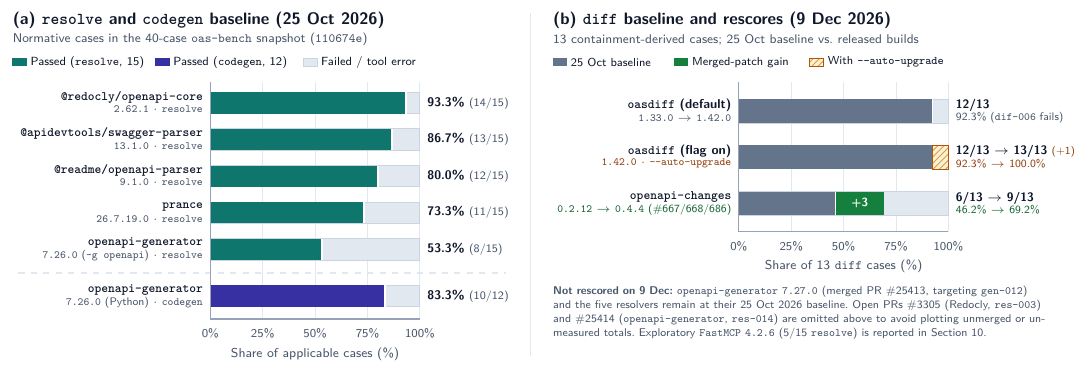}
\caption{Scorecards on the 40-case \texttt{oas-bench} study snapshot (\texttt{110674e}). Panel (a) shows the 25 October 2026 baseline across the 15 \texttt{resolve} and 12 \texttt{codegen} normative cases; panel (b) compares the 25 October baseline against the 9 December 2026 released-build rescores on the 13 containment-derived \texttt{diff} cases.}
\label{fig:5}
\end{figure}

End-to-end scorecards in \texttt{oas-\allowbreak{}bench}~\cite{ref3} show that the merged patches close their specific test cases while leaving substantial conformance gaps open across the ecosystem (Figure~\ref{fig:5}). On the initial 40-case baseline (25 October 2026, covering 15 \texttt{resolve}, 12 \texttt{codegen}, and 13 \texttt{diff} cases), resolvers passed between \texttt{8/15} (\texttt{openapi-\allowbreak{}generator 7.26.0}, alongside \texttt{10/12} on \texttt{codegen}) and \texttt{14/15} (\texttt{@redocly/\allowbreak{}openapi-\allowbreak{}core 2.62.1}), with \texttt{@apidevtools/\allowbreak{}swagger-\allowbreak{}parser 13.1.0} at \texttt{13/15}, \texttt{@readme/\allowbreak{}openapi-\allowbreak{}parser 9.1.0} at \texttt{12/15}, and \texttt{prance 26.7.19.0} at \texttt{11/15}. Among diff tools, \texttt{oasdiff 1.33.0} passed \texttt{12/13} (failing only cross-version \texttt{nullable}-to-type-array equivalence) and \texttt{openapi-\allowbreak{}changes 0.2.12} passed \texttt{6/13}. Rescoring released diff-tool builds on 9 December 2026 showed \texttt{openapi-\allowbreak{}changes 0.4.4} rising from \texttt{6/13} to \texttt{9/13}, passing all three \texttt{\$ref}-inlining, \texttt{\$ref}-retargeting, and cyclic-\texttt{\$ref} cases (\texttt{dif-\allowbreak{}011} through \texttt{dif-\allowbreak{}013}) addressed by PRs \texttt{\#667}, \texttt{\#668}, and \texttt{\#686}, while \texttt{oasdiff 1.42.0} (which ships \texttt{kin-\allowbreak{}openapi v0.153.0} and \texttt{go.yaml.in/\allowbreak{}yaml/\allowbreak{}v4 v4.0.0}, carrying the upstream YAML tab fix) reached \texttt{13/13} only once the adapter enabled \texttt{-{}-auto-\allowbreak{}upgrade} on cross-version pairs (\texttt{dif-\allowbreak{}006} still fails in default mode). The five resolvers and \texttt{openapi-\allowbreak{}generator 7.27.0} (which shipped PR~\texttt{\#25413}, targeting \texttt{gen-\allowbreak{}012}) were not rescored on 9 December 2026. On these scorecards, every evaluated resolver still fails at least one \texttt{resolve} case (1 to 7 of 15), and \texttt{openapi-\allowbreak{}changes 0.4.4} still diverges on 4 of 13 containment-derived \texttt{diff} cases.

\section{Implications}\label{sec:7}

\subsection{For the specification}\label{sec:7.1}

Three of the specification gaps above trace to questions the specification leaves open. Two more are fully specified and still mishandled, which points at how the text presents them rather than at what it says.

\textbf{No definition of breaking change.} Table~\ref{tab:7}'s 33.7\% is not a bug rate. It is the spread between two defensible rule sets applied to the same history, with \texttt{servers} alone accounting for 23 of 31 pairs. An informative appendix that separates schema containment (Section~\ref{sec:2.3}) from configurable operational policy (server URLs, removal of unreferenced components), with the policy exceptions called out, would let tools document where they depart from it instead of leaving users to discover the difference in CI.

\textbf{3.0 and 3.1 equivalence is left to tools.} \texttt{type: string, nullable: true} and \texttt{type: [string, "null"]} describe the same instance set (provided no \texttt{enum} or \texttt{const} excludes \texttt{null}), as do \texttt{minimum: 0, exclusiveMinimum: true} and \texttt{exclusiveMinimum: 0}. A description that migrates from 3.0 to 3.1 using exactly the translations the specification prescribes can be reported as breaking on every migrated property by a diff tool that lacks cross-version canonicalization. An equivalence table in the 3.0 to 3.1 migration guidance~\cite{ref10} would give diff and bundler authors a shared target.

\textbf{\texttt{nullable} in 3.1 is invisible to the official schema.} Because the OpenAPI 3.1 meta-schema delegates Schema Objects to JSON Schema 2020-12 by dynamic reference, and 2020-12 treats unknown keywords as annotations, a description or generator that validates against the official 3.1 schema in CI gets zero errors while shipping fields whose nullability has quietly disappeared (Table~\ref{tab:3}, Section~\ref{sec:6.4}). Unlike boolean \texttt{exclusiveMinimum} and \texttt{exclusiveMaximum}, which JSON Schema 2020-12 already rejects by type, \texttt{nullable} passes silently. Because JSON Schema intentionally keeps unknown keywords open for extensibility, closing the default meta-schema would break custom vocabularies. An opt-in strict 3.1 lint profile or disallow-list dialect forbidding \texttt{nullable} inside Schema Objects would turn these silent regressions into CI failures without restricting valid extensions.

\textbf{The \texttt{\$ref} sibling rule reverses between 3.0 and 3.1.} The same keywords next to \texttt{\$ref} are ignored in 3.0 and applied in 3.1 (Section~\ref{sec:2.2}). Both corpora use the construct in real descriptions (Table~\ref{tab:2}), yet a validator sitting under several Python OpenAPI libraries got the 3.0 side wrong until November 2026 (PR~\texttt{\#305}). A pair of side-by-side examples in each version's Reference Object and Schema Object sections, with the admitted instances spelled out, would cost a paragraph.

\textbf{Embedded \texttt{\$id} as base URI.} The behavior is fully specified by JSON Schema 2020-12 and RFC 3986 and is still implemented inconsistently (Redocly \texttt{\#1233}). OpenAPI 3.2's \texttt{\$self}~\cite{ref18} gives documents an explicit base URI, but it does not change the schema-level \texttt{\$id} rule, and migration guidance should say so.

\subsection{For tool authors}\label{sec:7.2}

The first lesson is to test behavior rather than text. Several defects in this paper survived existing tests that asserted output structure or change counts rather than admitted instances. \texttt{libopenapi}, for example, had tests asserting exactly one change for a \texttt{\$ref} swap. A fixture that says ``this instance must be accepted at this pointer, this one must be rejected'' is tool-independent, survives harmless re-serialization, and fails the moment meaning changes. Eight of the nine pull requests in Table~\ref{tab:8} carry regression tests derived from their reproductions that fail on the unfixed code, while the ninth (\texttt{\#670}) is a performance change verified by identical change sets and a new quick-hash parity test.

Traversal state should stay local. Recursive schemas are routine in both corpora (Section~\ref{sec:5.1}), so any loop check with a document-wide side effect will trigger on real inputs. Similarly, storing a base URI in the same object as a file location broke a lint rule when earlier contributors tried to fix \texttt{\$id}.

Root and external deserialization paths should be symmetric. The typeless-schema defect in \texttt{openapi-\allowbreak{}generator} (PR~\texttt{\#25414}) exists only because a schema reached through an external \texttt{\$ref} took a different code path from the same schema in the root file.

Diff engines need to canonicalize before they compare. An engine that does not map 3.0 and 3.1 forms onto one representation can flag a faithful migration as breaking on every migrated property.

Finally, YAML. \texttt{oasdiff} and \texttt{openapi-\allowbreak{}changes} read YAML through two forks of one Go scanner lineage, and a one-condition divergence from YAML 1.2.2 in that lineage removed Adyen and Amadeus from any analysis built on either tool. A project that pins a fork of a parser inherits the responsibility of tracking the parent's fixes.

\section{Threats to validity}\label{sec:8}

\textbf{Construct validity.} Disagreement is measured through the description's own examples, so the measurement is only as sensitive as the examples are varied (Section~\ref{sec:5.3}). Rare constructs with no example at the right pointer are invisible to it, so the corpus numbers are lower bounds on disagreement and should be read alongside the construct-specific defects documented in the public issues. Dropping \texttt{type: object} from 6,059 schemas accounts for at most 29 of the 35 APIs.guru disagreements because valid objects still validate, and synthetic negative probes would reveal more drift. The reference validator is itself a resolver (Section~\ref{sec:4.4}), so agreement with it is agreement with a sixth implementation. One of its defects was found and corrected during the study, and a defect shared by the reference and a tool under test would go unseen. The breaking-change comparison rests on whole-pair binary verdicts, which are coarser than per-change classification and nearly degenerate when one tool flags 98.9\% of readable pairs (Section~\ref{sec:5.6}). Likewise, containment measures wire-level JSON compatibility, not source compatibility of generated clients or operational metadata such as \texttt{servers}.

\textbf{Internal validity.}\par\nopagebreak
\begin{itemize}[leftmargin=1.6em,itemsep=2.5pt,topsep=3pt,beginpenalty=10000]

  \item \emph{Attribution scope and taxonomy.} Single-change counterfactual attribution credits only a single restored agreement and cannot isolate a disagreement caused by two interacting mutations. For the two unattributed instances (\texttt{formbricks/\allowbreak{}formbricks}, \texttt{jsdelivr/\allowbreak{}data.jsdelivr.com}), however, undoing all five modeled classes together (\texttt{explained\_\allowbreak{}by\_\allowbreak{}all}) also failed to restore agreement, ruling out interaction among those five classes because both stem from unresolved references in the generator's output. Mutation classes were defined by the author after inspecting the diffs, and a different partition could move counts between neighboring classes (Classes 1 and 2 in Table~\ref{tab:6} share one normalizer pass).

  \item \emph{Unevaluated pointers and extraction caps.} Unmapped or uninlined pointers reduced effective check counts across resolvers (Table~\ref{tab:5} footnote), and example extraction was capped at 200 per description in walk order (Section~\ref{sec:4.3}), leaving later pointers in very large descriptions unexercised.

  \item \emph{Single-rater labels and pinned builds.} Table~\ref{tab:3}'s deterministic priority rules, the attribution classes, the RQ5 cause labels, and the RQ6 disagreement causes were designed and assigned by a single rater (the author) without an independent precision/recall audit, and tool-failure counts combine invalid inputs with tool defects (Section~\ref{sec:5.3} separates them where the cause is known). RQ6 was scored once with \texttt{openapi-\allowbreak{}changes 0.2.12}, whereas the Stripe effects in Section~\ref{sec:6.1} were measured on later engine builds and are labeled as such.

\end{itemize}

\textbf{External validity.}\par\nopagebreak
\begin{itemize}[leftmargin=1.6em,itemsep=2.5pt,topsep=3pt,beginpenalty=10000]

  \item \emph{Corpus composition and harvest bias.} APIs.guru over-represents large, long-lived commercial APIs and is nearly all 3.0 and single-file. The GitHub corpus corrects for version and layout but applies a 10-star, 24-month-activity filter that excludes private and small public APIs. Because the two completed GitHub 3.1 queries searched \texttt{.yml} and \texttt{.yaml} files for unquoted \texttt{"openapi: 3.1"} within 2 KB to 384 KB while the three \texttt{filename:openapi} queries (the only route for \texttt{.json} descriptions and OpenAPI 3.0) stopped partway, and because code-first 3.1 frameworks (such as FastAPI, Springdoc, .NET, and Zod) frequently emit \texttt{.json} whereas hand-edited descriptions skew toward YAML, this harvest design can shift the GitHub 3.0-to-3.1 mix, the 20.7\% \texttt{nullable: true} prevalence, and the unattributed group's share relative to all GitHub OpenAPI files. In addition, the owner filter excluded measured tools and specification-example repositories only, so unmeasured OpenAPI tooling and documentation repositories (such as \texttt{scalar/\allowbreak{}scalar} and \texttt{fuma-\allowbreak{}nama/\allowbreak{}fumadocs}, which share one demo description in Table~\ref{tab:6}, and \texttt{hey-\allowbreak{}api/\allowbreak{}hey-\allowbreak{}api}) remain in the pool.

  \item \emph{Sampling and target-language scope.} The 90-description GitHub resolver sample selects top-starred closures up to 1 MB in each stratum (40 + 40 + 10) rather than a random draw from all 2,258. Prevalence figures (Section~\ref{sec:5.1}) cover the full corpora, whereas differential figures cover the samples. The \texttt{openapi-\allowbreak{}generator} client evaluation covers one target language (Python) and one normalizer configuration, while other generators share the parser and normalizer but have their own templates.

  \item \emph{Provider and ecosystem concentration.} The 123 RQ6 version pairs come from 56 APIs, with long-history providers (such as Adyen) contributing many pairs each. RQ6 also compares two tools from the Go ecosystem (\texttt{oasdiff} and \texttt{openapi-\allowbreak{}changes}), which explains why both shared the same Go YAML scanner failure mode.

\end{itemize}

\textbf{Reliability.} Tool versions, the APIs.guru commit, and the Git blob hash of every GitHub file are pinned. Independent re-fetching of 2,601 manifest entries (all 2,513 files in the 90-description resolver sample plus 88 random files across 60 additional descriptions, seed \texttt{20261011}) matched every recorded SHA-1 with 0 mismatches. Re-running the GitHub search later will return a different candidate pool, which is why the manifest, not the query, defines the corpus. The conformance suite, measurement scripts, GitHub manifest, and raw GitHub outputs are publicly released under the Apache License 2.0 in \texttt{oas-\allowbreak{}bench}~\cite{ref3} (Section~\ref{sec:10}).

\section{Related work}\label{sec:9}

Differential testing goes back to McKeeman~\cite{ref19}, and the randomized-program variant made famous by Csmith~\cite{ref20} found hundreds of compiler bugs by comparing implementations against one another. This study is differential in that sense, but the inputs are real descriptions rather than generated ones, and the oracle is behavioral (instance verdicts under a reference validator) rather than output equality. The attribution step borrows the single-change isolation idea of delta debugging~\cite{ref15}. The companion LookML study~\cite{ref1} applies the same Stage 1 versus Stage 2 framing to data-catalog ingestion, with a smaller tool population and a documentation-quote oracle in place of a formal specification.

Breaking-change detection for JSON data rests on the subschema relation. Habib et al.~\cite{ref12} give a canonicalization-based decision procedure and used it to find data-compatibility bugs. Pezoa et al.~\cite{ref21} formalized classical JSON Schema semantics, and Attouche et al.~\cite{ref22} extended the formalization to the 2019-09 and 2020-12 drafts, including annotations and dynamic references. The containment rule in Section~\ref{sec:2.3} is the operational form of behavioral subtyping~\cite{ref11} applied per request and response direction. The public breaking-change tools evaluated here encode their rules procedurally and disagree, which is the gap Section~\ref{sec:7.1} asks the specification to narrow.

Empirical work on web API evolution has mostly used OpenAPI descriptions as data about APIs rather than as inputs to tools. Li et al.~\cite{ref23} and Espinha et al.~\cite{ref24} documented how provider-side changes propagate to clients. Di Lauro, Serbout, and Pautasso~\cite{ref25} mined public repositories to track API size over commit histories and found non-monotonic growth. Serbout and Pautasso classified versioning practices~\cite{ref26} and semantic-versioning adherence~\cite{ref27} across large OpenAPI collections. Lercher et al.~\cite{ref28} studied microservice API evolution in practice, and Wittern et al.~\cite{ref29} ran a comparable two-corpus study for GraphQL schemas. Those studies and this one draw on overlapping sources (APIs.guru and GitHub), but the question here is different. Rather than asking how APIs change, I ask whether the tools that read their descriptions agree on what the descriptions say. Specification-driven testers such as RESTler~\cite{ref30} rest on the same assumption that the parser handed them the right types, patterns, and reference targets.

Conformance suites such as \texttt{test262} for ECMAScript~\cite{ref31} and the test suites for JSON Schema~\cite{ref32} and YAML~\cite{ref17} give their ecosystems a tool-independent oracle. OpenAPI has none covering 3.1, as \texttt{oascomply}~\cite{ref2} was the Initiative's attempt and is on hold. The regression tests contributed with the pull requests in Table~\ref{tab:8} are a small, distributed step in that direction.

\section{Conclusion}\label{sec:10}

OpenAPI tools usually parse the same files into the same trees and still mean different things by them. Across 457 sampled descriptions drawn from 4,211 public API descriptions, four of five resolvers agreed behaviorally on every example they could resolve. The fifth, \texttt{openapi-\allowbreak{}generator 7.26.0}, disagreed on 168 instances, mostly because its normalizer rewrites 3.1 schemas into 3.0 vocabulary while keeping the \texttt{openapi: 3.1.0} header. Two breaking-change detectors disagreed on a third of readable version pairs strictly over operational policy the specification leaves open. Recursive schemas are routine in both corpora (Section~\ref{sec:5.1}), yet in one engine a single cycle anywhere silenced most schema-level change reports. On one public Stripe version pair, the first fix raised breaking changes from 87 to 407, and the second uncovered 117 more behind changed references. Meanwhile, one in five active OpenAPI 3.1 descriptions still carries \texttt{nullable: true} and nothing in the official tooling will tell its authors.

Combining behavioral corpus judging, single-change counterfactual attribution, and targeted minimal descriptions in \texttt{oas-\allowbreak{}bench}~\cite{ref3} turned those measurements into nine upstream pull requests across six repositories, six of them merged or integrated alongside meaning-based regression fixtures. None of these defects was exotic. They came from a shared map that should have been per-schema, an early return that skipped comparing target schemas, a leading-slash check that should have been a full delimiter match, and one indentation comparison in a YAML scanner that used the wrong bound before indentation had been detected. What made them invisible was that nothing in the ecosystem checked meaning.

\subsection*{Future work}

\begin{itemize}[leftmargin=1.6em,itemsep=2.5pt,topsep=3pt]

  \item \textbf{Corpus coverage and remaining drift.} The resolver differential should be extended from the 90-description sample to all 2,258 GitHub descriptions, and RQ6 should be re-scored on newer releases of both detectors (\texttt{openapi-\allowbreak{}changes v0.5.0+}, which pins \texttt{pb33f/\allowbreak{}go-\allowbreak{}yaml v0.2.0}, and \texttt{oasdiff 1.42.0}, which ships \texttt{go.yaml.in/\allowbreak{}yaml/\allowbreak{}v4 v4.0.0}) so the 28 YAML-excluded pairs can enter comparison alongside per-change breaking-change diffing. Upstream, the first two attribution classes in Table~\ref{tab:6} remain open and account for the largest source of silent drift found.

  \item \textbf{Synthetic probing, OpenAPI 3.2, and broader tool ecosystems.} Because embedded examples yield only a lower bound on semantic drift (Section~\ref{sec:8}), generating synthetic positive and negative boundary instances directly from each schema would uncover silent regressions on rare constructs (\texttt{\$id}, \texttt{\$ref} siblings, \texttt{prefixItems}, and \texttt{unevaluatedProperties}) without relying on author-supplied examples. The conformance suite and differential harness should also expand further into OpenAPI 3.2 (adding \texttt{\$self} base-URI resolution and further coverage beyond the five initial 3.2 \texttt{diff} cases in \texttt{v0.1.0}, since 23 OpenAPI 3.2.0 files already appeared in the GitHub harvest), additional code-generation targets beyond Python (TypeScript, Java, Go, and standalone generators such as \texttt{oapi-\allowbreak{}codegen}, \texttt{openapi-\allowbreak{}typescript}, and \texttt{kiota}), and non-Go breaking-change detectors.

  \item \textbf{Standards migration guidance and specification baselines.} On the specification side, a documentation pull request against the official OpenAPI 3.0-to-3.1 migration guide (\texttt{OAI/\allowbreak{}learn.openapis.org} \href{https://github.com/OAI/learn.openapis.org/pull/230}{PR~\#230}, opened 10 December 2026 UTC, formally approved by two reviewers on 17 December 2026, and pending merge as of 21 December 2026) proposes adding the \texttt{nullable: true} meta-schema caveat from Section~\ref{sec:7.1}. Longer term, closing the remaining specification gaps calls for an opt-in strict 3.1 lint profile forbidding \texttt{nullable}, a shared 3.0-to-3.1 semantic equivalence table, and an informative breaking-change baseline separating schema containment from operational policy.

  \item \textbf{AI tool-calling consumers.} The same behavioral judging applies beyond classic OpenAPI consumers. An exploratory \texttt{oas-\allowbreak{}bench} run on a Model Context Protocol server framework (\texttt{FastMCP 4.2.6}, \texttt{from\_\allowbreak{}openapi}, scored 28 November 2026 in \texttt{results/\allowbreak{}2026-\allowbreak{}11-\allowbreak{}28-\allowbreak{}fastmcp-\allowbreak{}4.2.6.md}) passed \texttt{5/15} \texttt{resolve} cases and exposed an RFC 6901 JSON Pointer escaping defect in references into \texttt{paths}, where a resolution error yields an empty tool schema that accepts any input (\texttt{PrefectHQ/\allowbreak{}fastmcp} \href{https://github.com/PrefectHQ/fastmcp/issues/6899}{issue~\#6899}, filed 29 November 2026 UTC, independently confirmed on 1 December 2026, and assigned to the author on 18 December 2026). Consumers that translate OpenAPI descriptions into AI tool-calling interfaces are a natural next population for behavioral conformance testing.

\end{itemize}

\subsection*{Data and artifact availability}

The APIs.guru corpus is the public \texttt{openapi-\allowbreak{}directory} at commit \texttt{f04b8d0}~\cite{ref13}. The conformance suite, corpus scripts, GitHub manifest, and raw GitHub outputs are publicly available under the Apache License 2.0 in \texttt{oas-\allowbreak{}bench}~\cite{ref3} (\url{https://github.com/josephaxisa/oas-bench}; 40-case study snapshot at commit \texttt{110674e}; archival release \texttt{v0.1.0} at commit \texttt{85b3cc05}, \url{https://doi.org/10.5281/zenodo.25343952}, which retains all 40 study cases and adds five post-study OpenAPI 3.2 \texttt{diff} cases, \texttt{dif-\allowbreak{}014} through \texttt{dif-\allowbreak{}018}, for 45 cases total alongside a \texttt{kin-\allowbreak{}openapi 0.153.0} adapter for 9 tools). The repository contains the specification-grounded fixtures (\texttt{cases/}), pinned tool configuration (\texttt{tools.json}), dated baseline and post-fix scorecards (\texttt{results/}), corpus measurement scripts (\texttt{study/\allowbreak{}*.py}), the SHA-1 GitHub manifest (\texttt{study/\allowbreak{}data/\allowbreak{}github-\allowbreak{}manifest.jsonl}), and raw GitHub outputs (\texttt{study/\allowbreak{}data/\allowbreak{}github-\allowbreak{}summary.json}, \texttt{github-\allowbreak{}pool-\allowbreak{}measures.jsonl}, \texttt{github-\allowbreak{}resolve.jsonl}, \texttt{github-\allowbreak{}attribution.jsonl}, \texttt{github-\allowbreak{}codegen.jsonl}). Table~\ref{tab:3}'s six-bucket classification follows the deterministic priority rules in Section~\ref{sec:4.2} over those pinned root documents, and every upstream regression fixture also lives in the public pull requests listed in Table~\ref{tab:8}.

\subsection*{Acknowledgements}

The author thanks Dave Shanley (\texttt{pb33f/\allowbreak{}libopenapi}), Reuven Harrison (\texttt{oasdiff}), William Cheng (\texttt{OpenAPITools/\allowbreak{}openapi-\allowbreak{}generator}), and Artur Maciag (\texttt{python-\allowbreak{}openapi/\allowbreak{}openapi-\allowbreak{}schema-\allowbreak{}validator}) for reviewing, verifying, and merging the patches described in Section~\ref{sec:6}, as well as \texttt{@vadyvas} (Redocly) for reviewing the open \texttt{\$id} pull request.

\subsection*{Funding and competing interests}

This work received no external grant funding. The author is employed as a Software Engineer at Google LLC. The views, analysis, and code presented in this paper are solely the author's own and do not represent those of Google LLC. This study was carried out on personal time and personal hardware using only public specifications, public API descriptions, and publicly released tools, and all upstream contributions and the companion benchmark were published under the author's personal identity. Other than employment at Google LLC (whose public \texttt{googleapis.com} descriptions appear in the APIs.guru directory, including the three pairs noted in Section~\ref{sec:5.6}), the author has no affiliation with or financial interest in any of the tool projects or API providers named and declares no other competing financial or non-financial interests. API descriptions used as corpus subjects (including those published by Stripe, Adyen, Amadeus, DocuSign, and Vercel) were read from public sources, and none of those organizations participated in or sponsored the work.

\end{document}